\documentclass[sigconf,nonacm]{acmart}
\newcommand{\arxivversion}{}
\usepackage{booktabs}
\usepackage{enumitem}
\usepackage{tikz}
\usetikzlibrary{arrows.meta,positioning,calc,patterns}
\usepackage{pgfplots}
\pgfplotsset{compat=1.17}
\usepackage{algorithm}
\usepackage{algpseudocode}
\usepackage[capitalise,noabbrev]{cleveref}

\newcommand{\sys}{\textsc{ContextOnce}}
\newcommand{\ctx}{\kappa}
\newcommand{\para}[1]{\par\vspace{3pt}\noindent\textbf{#1}}
\definecolor{planc}{HTML}{2B6CB0}
\definecolor{execc}{HTML}{C05621}
\definecolor{snp}{HTML}{C53030}
\definecolor{shared}{HTML}{EDF2F7}

\begin{document}
\title{Computing Each Sequence Context Once: Content-Addressed Convolution for Cohort-Scale Genomic Sequence Models}

\author{Taolue Yang}
\affiliation{\institution{Temple University}\city{Philadelphia}\state{PA}\country{USA}}
\author{Youyuan Liu}
\affiliation{\institution{Temple University}\city{Philadelphia}\state{PA}\country{USA}}
\author{Bo Jiang}
\affiliation{\institution{Temple University}\city{Philadelphia}\state{PA}\country{USA}}
\author{Qi Chen}
\affiliation{\institution{Temple University}\city{Philadelphia}\state{PA}\country{USA}}
\author{Miao Yin}
\affiliation{\institution{University of Texas at Arlington}\city{Arlington}\state{TX}\country{USA}}
\author{Xinghua Mindy Shi}
\affiliation{\institution{Temple University}\city{Philadelphia}\state{PA}\country{USA}}
\author{Sian Jin}
\affiliation{\institution{Temple University}\city{Philadelphia}\state{PA}\country{USA}}
\renewcommand{\shortauthors}{Yang et al.}

\begin{abstract}
Sequence-to-function models in genomics are now applied to whole cohorts,
one haplotype at a time, although the haplotypes at a locus differ at only
a few positions. We describe \sys{}, an exact execution scheme for the
convolutional layers of such models. A planning pass labels every
activation with an integer that identifies the input sequence inside its
receptive field; an execution pass then evaluates each label once per
layer, no matter how many windows, haplotypes or offsets carry it. Each
layer becomes a gather followed by a matrix product over distinct inputs,
and a per-layer rule decides when to split the product by kernel tap. The
plan is a function of sequence only, so one plan serves every model with
the same layer geometry, and its size can be predicted from a VCF before
any model is run (within 0.6\% on SNV data). Attention layers and output
heads are evaluated once per distinct window, which keeps hybrid models
exact. For ChromBPNet on the 6{,}404 haplotypes of 1000 Genomes
chromosome 6, the scheme runs 15.6$\times$ faster than compiled
whole-window deduplication and 2.5--3.4$\times$ faster than an idealised
form of per-window reuse against the reference, and agrees with the dense
model to fp32 rounding. It needs no variant coordinates or alignment, and
therefore applies unchanged to pangenome graph paths. The advantage
persists at reduced precision and widens with cohort size. All 1.09
billion haplotype windows of the chromosome are scored in 6.4 minutes on
two GPUs. Over 15 published convolutional and hybrid models, the gain
against compiled baselines ranges from parity to 25$\times$, with
1.7--7.9$\times$ for the hybrids Enformer, Borzoi and AlphaGenome.

\end{abstract}
\maketitle

%=====================================================================
\section{Introduction}
%=====================================================================
Sequence-to-function models predict molecular phenotypes from DNA. Most
are convolutional networks, such as ChromBPNet
\cite{pampari2024chrombpnet}, BPNet \cite{avsec2021bpnet}, SpliceAI
\cite{jaganathan2019spliceai} and Basenji2 \cite{kelley2020basenji2}, or
hybrids such as Enformer and Borzoi
\cite{avsec2021enformer,linder2025borzoi} that run a transformer on the
output of a convolutional stem. These models now run on personal genomes.
Personalised variant-effect prediction scores each clinical variant in every
haplotype of thousands of genomes \cite{schilder2026pvep}; expression models
are trained and evaluated on individual sequences
\cite{he2024personal,spiro2025sagenet}; variant-effect atlases score
millions of variants across many cell-type models \cite{marderstein2026atlas}.
\Cref{tab:survey} lists published examples. The input is a cohort of $N$
haplotypes at each of $T$ loci. For 1000 Genomes chr6 that is
$N\cdot T\approx1.09$ billion windows, about 11 GPU-days of plain
inference.

\begin{figure*}[t]
\centering
\resizebox{0.92\textwidth}{!}{\input{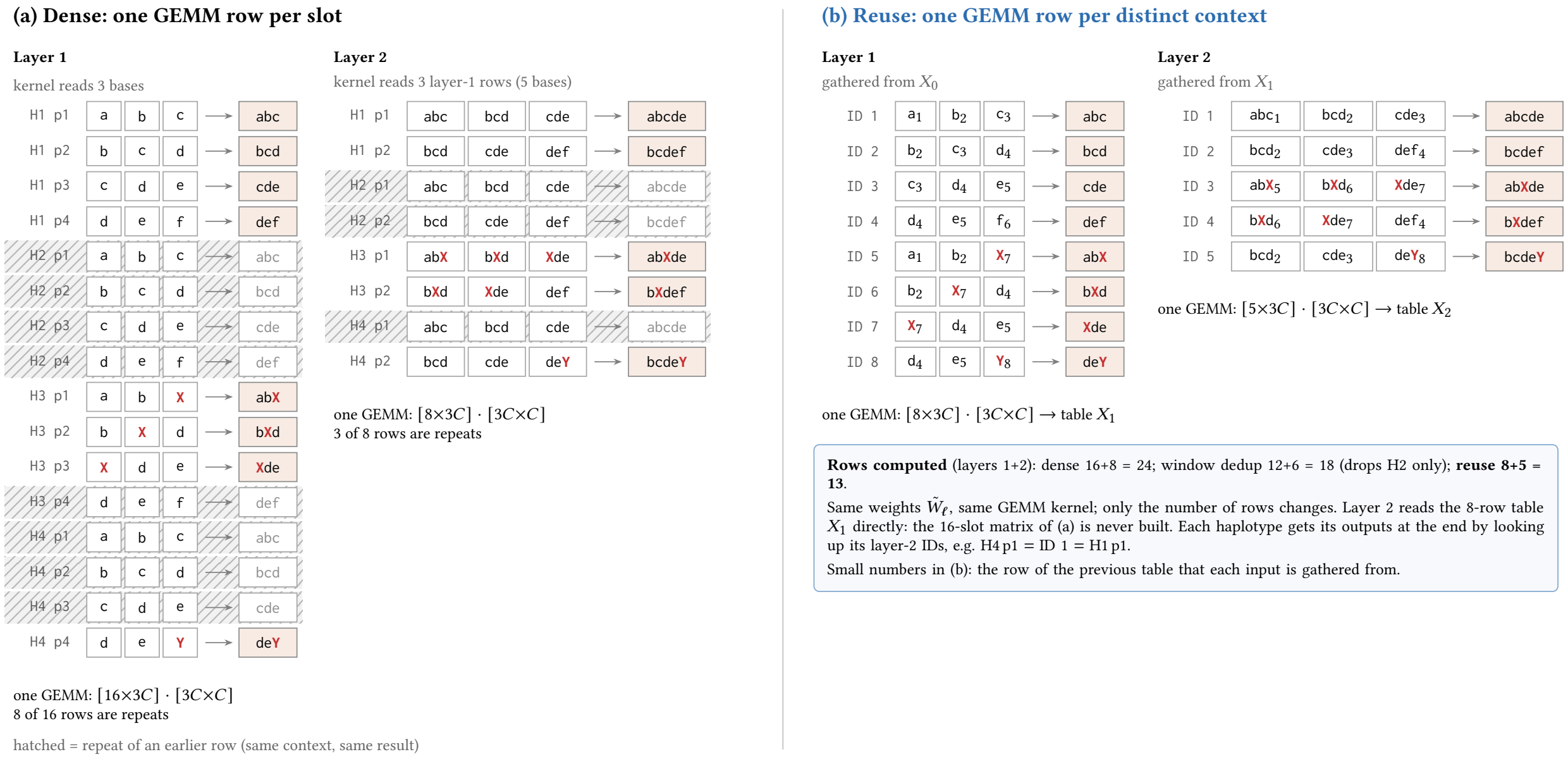}}
\caption{Two $k{=}3$ layers on four toy haplotypes (H1=H2=\texttt{abcdef};
H3 and H4 carry one SNV each). (a) Dense GEMM: one row per slot; hatched rows
repeat earlier rows. (b) \sys{}: one row per distinct context, gathered
from the previous layer's compact table. Rows over both layers: dense 24,
window dedup 18, \sys{} 13; H4's first layer-2 context (\texttt{abcde})
misses its SNV and is shared with H1.}
\label{fig:gemm}
\end{figure*}

These windows are highly redundant. Most haplotypes at a locus differ at a
handful of sites, and a convolutional activation depends only on a bounded
stretch of input. Two existing ideas exploit part of this. Window
deduplication runs only distinct windows, but a single rare variant makes a
window distinct and forces a full recomputation. \emph{Reference-cone}
methods (fastISM \cite{nair2022fastism}, Krypton \cite{nakandala2019krypton},
SIGE \cite{li2022sige}) cache a reference input and recompute only each
change's receptive-field cone. They still recompute a common variant's cone
in every window that carries it, and they cannot share across offsets or
between two non-reference inputs.

\sys{} removes both limits by naming activations by content
(\cref{fig:gemm}). Layer~0 assigns an exact integer ID to each distinct
first-layer receptive field (a 21-mer in ChromBPNet). Layer $\ell$ assigns an
ID to each distinct tuple of layer-$(\ell{-}1)$ IDs read by its kernel. Equal IDs imply equal activations, in any window, haplotype
or position. A planning pass computes these IDs for a whole batch with GPU
sorts. An execution pass then runs each layer as one GEMM over the layer's
distinct \emph{inputs}, whose per-tap partial products are gathered and
added to form each distinct context. The plan never touches weights, so it is reused
across model folds and cell types.

The redundancy itself can also be reached from the other side. If every
window is aligned to reference coordinates, a cone can be cached under its
position and the alleles it covers and reused by every window carrying
them. We build an ideal version of this allele-keyed cache and find that it
computes only 0.1--0.7\% more rows than \sys{} and takes 3--7\% more time
(\cref{sec:ablation}): both
compute each distinct local haplotype once, and \cref{sec:model} counts
exactly these. Content IDs reach that optimum without coordinates,
variant normalisation or alignment, so the same plan serves VCF cohorts,
pangenome graph paths and any other set of sequences, and it also shares
repeated content at different positions.

On ChromBPNet over 6{,}404 haplotypes of 1000 Genomes chr6, \sys{} is
15.6$\times$ faster than tuned whole-window deduplication and
2.5--3.4$\times$ faster than idealised per-window reference reuse, depending
on the data and the reference, with outputs equal to fp32 rounding. Count predictions for all 1.09 billion windows of chr6 are
written in 6.4 minutes on two GPUs, starting from the VCF. Across 15 published models the gain over compiled baselines is 1.0--25$\times$; in the hybrids
only the convolutional stem is shared, and attention bounds the gain to
1.7--7.9$\times$.

The contributions of this paper are as follows:
\begin{itemize}[noitemsep,topsep=3pt,leftmargin=*]
  \item \textbf{An exact, content-addressed execution plan}
        (\cref{sec:design}): built from sequence alone by sort-based
        uniquing, it computes each distinct receptive-field context once
        per convolutional layer of a CNN or hybrid, across any inputs and
        offsets. This removes the cross-window redundancy that existing
        exact methods leave unused.
  \item \textbf{Tap-factorized execution} (\cref{sec:tap}): the GEMM runs
        over distinct layer inputs, and each context is a gather-add of
        per-tap partial products. It is exact, pays off because content IDs
        make input tables much smaller than output tables, and is
        1.70$\times$ faster than a fused gather-GEMM kernel on ChromBPNet's
        residual layers; a roofline rule decides per layer, and on our GPU
        no model slows by more than 1\%.
  \item \textbf{A cost model from a VCF alone} (\cref{sec:model}): plan
        rows equal distinct receptive-field substrings, which predicts
        reuse, reference-cone and deduplication work on SNV data to within
        0.6\%. Time per row is near-constant per kernel, so rows explain
        run time.
  \item \textbf{An evaluation that separates the new gain from the known
        one} (\cref{sec:eval}): on the same kernels, \sys{} is
        2.5--3.4$\times$ faster than idealised reference-cone reuse and
        15.6$\times$ faster than tuned deduplication. It covers reduced
        precision, cohorts of up to 409{,}600 haplotypes, a
        whole-chromosome pipeline, 15 published architectures, and the
        workloads where it does \emph{not} help.
\end{itemize}

%=====================================================================
\section{Background}\label{sec:bg}
%=====================================================================
\subsection{Genomic sequence models}
A sequence-to-function model takes a one-hot DNA window and predicts
a measured molecular signal, such as chromatin accessibility, protein
binding, transcription initiation, splicing or gene expression. The models
are trained on the reference genome and then applied to sequences that
were never measured. Architectures differ, but most published models begin
with convolutions on raw sequence, for two reasons. The signal is local:
regulatory proteins recognise motifs of 6--20\,bp, and a first-layer filter
is in effect a learned motif scanner applied at every position. The input
is also long: at one token per base, a window of 2--524\,kb is too long for
self-attention, whose cost is quadratic in length.

Not every model begins this way. DNA language models
such as DNABERT and Nucleotide Transformer
\cite{ji2021dnabert,dallatorre2025nt} are transformers over $k$-mer
tokens. These two read at most about 12\,kb and are pre-trained without
functional labels; on regulatory prediction such models have not
outperformed supervised models on one-hot sequence \cite{tang2025glm}.
Their attention
is non-local from the first layer, so they have no bounded receptive field
to share. \sys{} targets models with a
convolutional front end, in three families.

\para{Base-resolution dilated CNNs.} BPNet \cite{avsec2021bpnet},
ChromBPNet \cite{pampari2024chrombpnet}, ProCapNet
\cite{cochran2024procapnet} and CLIPNET \cite{he2024clipnet} read 1--2\,kb
and predict a per-base profile; SpliceAI \cite{jaganathan2019spliceai} and
Pangolin \cite{zeng2022pangolin} read 10--15\,kb and predict splice sites.
They stack residual convolutions with growing dilation and no pooling, so
every layer keeps one activation per base.

\para{Pooled CNNs.} Basenji2 \cite{kelley2020basenji2}, ExPecto
\cite{zhou2018expecto}, Xpresso \cite{agarwal2020xpresso} and p-SAGE-net
\cite{spiro2025sagenet} predict expression or coverage tracks from tens to
hundreds of kb. Convolutions alternate with pooling, which shortens the
sequence stage by stage.

\para{Hybrids.} Enformer \cite{avsec2021enformer} and Borzoi
\cite{linder2025borzoi} read 196\,kb and 524\,kb. A convolutional stem with
pooling reduces the input to 128-bp bins, and transformer layers then
relate distant bins. The stem runs at the highest resolution and is a large
share of the run time (\cref{sec:eval}).

In all three, an early activation depends only on a short stretch of bases
around its position; this is the property \sys{} uses. A model is also rarely run alone: it is
trained as several \emph{folds} on different data splits, whose scores are
averaged, and often once per cell type, so one set of sequences is scored
by many models.

\subsection{Inference over a population}
These models are increasingly run on the genomes of individuals rather than
on the reference (\cref{tab:survey}). A \emph{haplotype} is one of an
individual's two chromosome copies; a \emph{phased} VCF lists, per
haplotype, which alternative alleles it carries. Most alleles are
single-base substitutions (SNVs); indels insert or delete bases and shift
later positions. A pangenome graph (GFA) stores the same haplotypes as
paths through shared sequence. A \emph{locus} is a genomic position at
which the model is evaluated, and a \emph{window} is the $L$-bp sequence of
one haplotype centred there. A cohort of $N$ haplotypes yields $N$ windows
per locus, most of them identical or nearly so.

\begin{table*}[t]
\centering\small
\caption{Published studies that run a sequence model over many genomes.}
\label{tab:survey}
\begin{tabular}{@{}l l l l@{}}
\toprule
model & family & published many-genome use & genomes\\
\midrule
ChromBPNet & dilated CNN & per-individual models \cite{magnitov2026individual} & 5\\
CLIPNET & dilated CNN; pooled original & personal initiation profiles \cite{he2024personal} & 58 LCLs\\
SpliceAI, Pangolin & dilated CNN & personal variant effects (pVEP) \cite{schilder2026pvep} & ${\sim}$3{,}800\\
p-SAGE-net & pooled CNN & personal expression \cite{spiro2025sagenet} & 859 ROSMAP, 205 GTEx\\
ExPecto, Basenji2, Xpresso & pooled CNN & personal expression \cite{huang2023personal} & 421 Geuvadis\\
DeepCRE & pooled CNN & crop genomes \cite{peleke2024deepcre} & 14 tomato; 1{,}135 \emph{A.~thaliana}\\
Drosophila Basenji & pooled CNN & F1 crosses \cite{sigalova2025dmel} & 9 parental lines\\
Enformer & hybrid & personal expression, fine-tuning \cite{sasse2023personal,huang2023personal,drusinsky2026variformer,rastogi2026finetune} & 421--742\\
Borzoi, Flashzoi & hybrid & proteomics fine-tuning \cite{vaz2025borzoi}; pVEP \cite{schilder2026pvep} & 54{,}219 UK Biobank\\
AlphaGenome & hybrid & personal expression \cite{kashyap2025alphagenome} & 953 GTEx\\
DanQ, small Enformer & conv + RNN; hybrid & maize alleles \cite{wrightsman2024grasses} & 26 lines\\
\bottomrule
\end{tabular}
\end{table*}

\subsection{Running example: ChromBPNet}
We describe \sys{} on ChromBPNet and extend it to the other models in
\cref{sec:other}. ChromBPNet maps a window of $L=2{,}114$\,bp to a 1{,}000-bp
profile and a log count. Its tower is a width-21 convolution followed by
eight residual dilated convolutions with $C=512$ channels and zero padding:
\begin{align}
  h_0[p] &= \mathrm{ReLU}\big(W_0\,x[p{-}10..p{+}10] + b_0\big),\label{eq:l0}\\
  h_\ell[p] &= h_{\ell-1}[p] + \mathrm{ReLU}\big(W_\ell\,u_\ell[p] + b_\ell\big),\quad \ell=1..8,\label{eq:res}\\
  u_\ell[p] &= \big[h_{\ell-1}[p{-}d_\ell];\,h_{\ell-1}[p];\,h_{\ell-1}[p{+}d_\ell]\big],\qquad d_\ell=2^\ell.\label{eq:taps}
\end{align}
Linear heads read $h_8$. ChromBPNet also runs a frozen 4-layer, 128-channel
\emph{bias network} of the same form, which models the assay's sequence bias;
its outputs are combined with those of the main (\emph{accessibility}) tower. Each residual layer is one GEMM of $M$ rows,
\begin{equation}
  [M\times3C]\cdot[3C\times C],\qquad 3C^2\approx0.79\text{M multiply-adds per row},\label{eq:gemm}
\end{equation}
so the cost of a layer is proportional to its row count $M$.

The activation $h_\ell[p]$ depends on input positions $p\pm r_\ell$, its
\emph{receptive field}, where
\begin{equation}
  r_\ell = 10+\sum_{j=1}^{\ell}2^j = 2^{\ell+1}+8,\qquad
  f_\ell = 2r_\ell+1 = 21,25,33,\dots,1{,}041.\label{eq:rf}
\end{equation}
An SNV therefore changes 21 positions at layer~0 and 1{,}041 at layer~8:
about 13\% of the eight residual layers' rows of one window.

\subsection{Sources of redundancy}
\begin{figure}[t]
\centering
\begin{tikzpicture}
\begin{semilogyaxis}[width=\columnwidth, height=5.5cm,
  xlabel={layer $\ell$}, ylabel={rows (1000G chr6 s50)},
  xmin=-0.3, xmax=8.3, xtick={0,...,8}, ymin=5e6, ymax=1e11,
  legend style={font=\scriptsize, at={(0.5,-0.30)}, anchor=north, draw=none}, legend columns=2,
  grid=major, grid style={black!10}, tick label style={font=\scriptsize}, label style={font=\small}]
\addplot[black, dashed, thick, domain=0:8, samples=2] {46232461240};
\addlegendentry{dense $WL$}
\addplot[black!60, thick, domain=0:8, samples=2] {602185584};
\addlegendentry{window dedup $DL$}
\addplot[execc, thick, mark=square*, mark size=1.4pt] coordinates
  {(0,127351519) (1,130692088) (2,137181232) (3,149562695) (4,172517909) (5,213062458) (6,278665771) (7,370245333) (8,472151854)};
\addlegendentry{reference cone}
\addplot[planc, very thick, mark=*, mark size=1.5pt] coordinates
  {(0,10888978) (1,11715025) (2,13345833) (3,16602295) (4,23239348) (5,36932130) (6,65491276) (7,124640751) (8,238230939)};
\addlegendentry{content IDs (\sys{}) $n_\ell$}
\end{semilogyaxis}
\end{tikzpicture}
\caption{Rows computed per layer (\cref{eq:rows}), ChromBPNet, 1000G chr6
s50, $N{=}6{,}404$ (21.9M windows, 284{,}856 distinct).}
\label{fig:layers}
\end{figure}
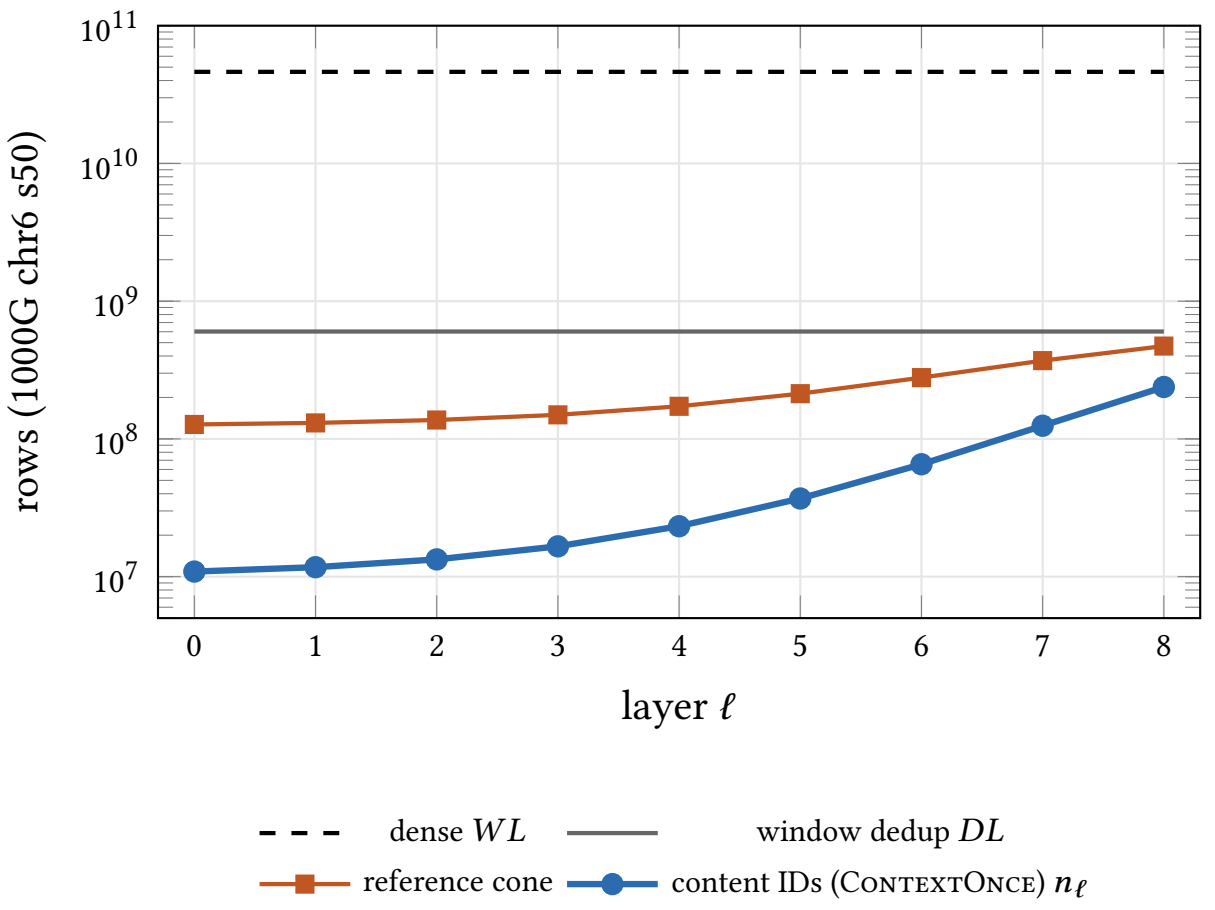

Take the $W$ haplotype windows of one locus, $D$ of them distinct. Four
strategies compute progressively fewer rows per residual layer:
\begin{align}
  M^{\text{dense}}_\ell &= W L, \label{eq:rows}\\
  M^{\text{dedup}}_\ell &= D L,\nonumber\\
  M^{\text{cone}}_\ell &= L + \textstyle\sum_{w=1}^{D}\big|\mathrm{cone}_\ell(w)\big|,\nonumber\\
  M^{\text{\sys{}}}_\ell &= n_\ell = \text{\#\,distinct contexts at layer }\ell. \nonumber
\end{align}
Here $\mathrm{cone}_\ell(w)$ is the set of positions of window $w$ within
$r_\ell$ of a non-reference allele; this is what reference-cone methods
\cite{nair2022fastism,nakandala2019krypton} compute. \Cref{fig:layers} shows
all four on real data: content IDs compute 55$\times$ fewer rows than
window dedup at layer~0 and 2.5$\times$ fewer at layer~8. The gap between the last two is the
\emph{cross-input} redundancy. A variant carried by $k$ distinct windows
costs $k$ cones under $M^{\text{cone}}$ and about one under $n_\ell$, unless
other variants fall inside its cone. \Cref{sec:model} gives $n_\ell$ in
closed form.

\subsection{Prior work}\label{sec:related}
\para{Genomic inference tools.} Standard variant scorers and toolkits
(ENCODE \texttt{variant-scorer}, gReLU, bpnet-lite, tangermeme
\cite{schreiber2025tangermeme}) run a full forward pass for every window.
GenVarLoader \cite{laub2025gvl} builds personal sequences quickly but reuses
no model computation.
\para{Incremental inference against a reference.} Krypton
\cite{nakandala2019krypton} casts occlusion explanations as incremental view
maintenance over a cached base image. SIGE \cite{li2022sige} recomputes
edited regions of a cached image. fastISM \cite{nair2022fastism} does the
same for genomic mutagenesis of a single window. Video systems reuse previous frames
\cite{cavigelli2017cbinfer,parger2022deltacnn}. All share one known base input
at known positions. \sys{} discovers sharing by content among arbitrary
inputs and offsets (\cref{sec:design}), and our reference-cone baseline
(\cref{sec:ablation}) is their best case.
\ifdefined\arxivversion
Concurrently with this work, ShiftCache \cite{barazandeh2026shiftcache}
extends reference reuse to indels in hybrid encoders: it copies encoder
output bins from encodings of the reference shifted by each indel offset
and recomputes the remaining bins in tiles. It is anchored to one reference
window and reports no gain on personal haplotypes, the workload addressed
here.
\fi
\para{Approximate reuse.} Deep Reuse \cite{ning2019deepreuse,ning2019adaptive},
input-similarity accelerators \cite{riera2018reuse} and shift-based streaming
reuse \cite{kechris2025streaminnc} cluster or quantise activations at run
time. They trade accuracy for speed and re-plan for each model. \sys{} is exact
and weight-independent. Deep Reuse also reuses partial products of input
sub-vectors. The tap factorization of \cref{sec:tap} is the kn2row decomposition of a
convolution into per-tap GEMMs and shifted sums
\cite{vasudevan2017kn2row}; on a dense input it saves no FLOPs. What is new
is that content IDs make a layer's input table much smaller than its context
table, which is what makes the decomposition pay, and the per-layer rule
that decides when.
\para{Caching and memoization.} Inference caches reuse results for
repeated or similar requests \cite{kwon2023vllm,zheng2024sglang}; a
cohort-level cache of variant cones keyed by position and alleles is the
genomic analogue, and our ideal allele-keyed baseline
(\cref{sec:ablation}) is its upper bound.
Content IDs are the coordinate-free form of the same memoization:
hash-consing of every activation by what it is computed from.
\para{Redundancy-free plans.} HAG \cite{jia2020hag} precomputes shared
neighbour aggregations for GNNs, also exactly and model-agnostically. Our IDs
follow the Weisfeiler--Leman refinement pattern \cite{weisfeiler1968}, or
hash-consing of the convolution's expression DAG, applied to dilated
receptive fields across a population of inputs. In genomics, PBWT
\cite{durbin2014pbwt} counts and matches distinct local haplotypes, the
quantity our cost model (\cref{sec:model}) sums; \sys{} turns that count into model
computation without alignment. Prefix
caching in LLM serving \cite{kwon2023vllm,zheng2024sglang} shares exact
prefixes across requests; local convolutions allow sharing of any interior
context, not only prefixes. Dense sliding-window CNNs
\cite{giusti2013scanning,sermanet2014overfeat} share overlapping windows of
one input.
\para{Computing on compressed data.} TADOC and CompressDB
\cite{zhang2021tadoc,zhang2022compressdb} run analytics directly on
grammar-compressed data. Factorized learning
\cite{kumar2015orion,chen2017morpheus} pushes linear algebra through joins
so that each distinct tuple of a normalized table is multiplied once, and
compressed linear algebra \cite{elgohary2016cla} multiplies each distinct
column value once. \sys{} applies the same principle to neural inference
over a population, where the repeated units are receptive fields found by
content, not rows named by a key.

%=====================================================================
\section{Design}\label{sec:design}
%=====================================================================
\sys{} runs in two passes. \textbf{Pass~1} (planning) assigns every
activation slot an exact content ID and emits, per layer, one row of input
IDs for each distinct context. It uses only sequences: no weights and no
floating point. \textbf{Pass~2} (execution) runs the model over the plan's
compact tables. \Cref{fig:gemm} shows both on a toy batch.

\subsection{Content identifiers}\label{sec:ids}
\begin{definition}[Content ID]
The ID of slot $p$ of a window at layer $\ell$ is
\begin{align}
\ctx_0(p)&=\mathrm{id}_0\big(x[p{-}10..p{+}10]\big),\label{eq:id0}\\
\ctx_\ell(p)&=\mathrm{id}_\ell\big(\ctx_{\ell-1}(p{-}d_\ell),\;\ctx_{\ell-1}(p),\;\ctx_{\ell-1}(p{+}d_\ell)\big),\label{eq:idl}
\end{align}
where $\mathrm{id}_\ell$ numbers the distinct keys of a batch $1..n_\ell$,
positions outside the window read a sentinel base, and $\ctx_{\ell-1}=0$
outside the window.
\end{definition}
\Cref{eq:idl} mirrors \cref{eq:res,eq:taps}: the key of a slot is exactly
the list of things its activation is computed from. By induction,
\begin{equation}
  \ctx_\ell(p)=\ctx_\ell(p') \;\Longrightarrow\; h_\ell[p]=h_\ell[p']\label{eq:sound}
\end{equation}
for any two slots $p,p'$ of any two windows. Computing $h_\ell$ once per ID
is therefore exact; the only numerical difference from the stock model is
GEMM summation order.

\subsection{Pass 1: plan construction}
\Cref{alg:plan} plans a \emph{chunk} of windows. Keys are packed into
integers exactly. A layer-0 key is a 21-mer over a 6-letter alphabet
(4 bases, N, sentinel), and a layer-$\ell$ key is a triple of IDs:
\begin{align}
  K_0(p) &= \textstyle\sum_{j=0}^{20} x[p{-}10{+}j]\cdot 6^{20-j} \;<\; 6^{21}<2^{63},\label{eq:k0}\\
  K_\ell(p) &= \big(\lambda\ll 42\big)\,|\,\big(\ctx_{\ell-1}(p)\ll 21\big)\,|\,\rho
  \quad\text{if } n_{\ell-1}<2^{21},\label{eq:kl}
\end{align}
with $\lambda,\rho=\ctx_{\ell-1}(p\mp d_\ell)$; for larger tables two exact
32-bit pairings replace \cref{eq:kl}, and chunk size keeps IDs below $2^{31}$.
Each \textsc{Unique} is one \texttt{torch.unique}, a GPU sort with an
inverse map. The minimum position of each class is its representative, and
the representative's three input IDs (left, centre, right) form the \emph{taps} row
\begin{equation}
  T_\ell[i] = (\lambda_i,\,c_i,\,\rho_i),\qquad i=1..n_\ell.\label{eq:tapsrow}
\end{equation}
The plan is the 21-mer table $R$, the taps $T_1..T_8$, and the final IDs over
the head span. It is shared by every model with the same shape. Two details
keep Pass~1 cheap. \Cref{eq:k0} is evaluated by doubling,
$K^{(a+b)}(p)=K^{(a)}(p)\cdot6^{b}+K^{(b)}(p{+}a)$, in five passes over the
$D\times L$ slots instead of materialising all 21 bases per slot. The profile
head reads the final IDs over the head span directly (\cref{eq:heads}) and
needs no per-window index of its $1{,}000\times75$ taps.

\begin{algorithm}[t]
\caption{Pass 1 for $D$ windows of length $L$.}\label{alg:plan}
\small
\begin{algorithmic}[1]
\State $K_0[w,p]\gets\sum_{j=0}^{20}x[w,p{-}10{+}j]\cdot6^{20-j}$ \Comment{\cref{eq:k0}}
\State $(\ctx_0,\mathit{rep})\gets\textsc{Unique}(K_0)$; $R\gets$ 21-mers at $\mathit{rep}$
\For{$\ell=1..8$, $d=2^\ell$}
  \State $\lambda\gets\ctx_{\ell-1}[\cdot,p{-}d]$, $\rho\gets\ctx_{\ell-1}[\cdot,p{+}d]$ \Comment{0 outside}
  \State $(\ctx_\ell,\mathit{rep})\gets\textsc{Unique}(\text{pack}(\lambda,\ctx_{\ell-1},\rho))$ \Comment{\cref{eq:kl}}
  \State $T_\ell\gets[\lambda,\ctx_{\ell-1},\rho]$ at $\mathit{rep}$ \Comment{$n_\ell\times3$}
\EndFor
\end{algorithmic}
\end{algorithm}

\subsection{Pass 2: gather-GEMM execution}\label{sec:exec}
Each layer keeps a table $X_\ell\in\mathbb{R}^{(n_\ell+1)\times C}$ whose
row~$i$ holds $h_\ell$ for ID $i$, and whose row 0 is zero (padding). Layer 0
is one GEMM on the one-hot table $R$. A residual layer is
\begin{align}
  G &= \big[X_{\ell-1}[\lambda];\;X_{\ell-1}[c];\;X_{\ell-1}[\rho]\big]
     \;\in\mathbb{R}^{n_\ell\times3C},\label{eq:gather}\\
  X_\ell[i] &= X_{\ell-1}[c_i] + \mathrm{ReLU}\big(G[i]\,\tilde W_\ell + b_\ell\big),\label{eq:exec}
\end{align}
with $\tilde W_\ell\in\mathbb{R}^{3C\times C}$ the stacked kernel. This is
\cref{eq:res} with slots replaced by IDs and has no cache lookup, hashing or
branching. Our fused Triton \cite{tillet2019triton} kernel gathers the three input rows directly
from $X_{\ell-1}$ while loading GEMM tiles, and applies bias, ReLU and the
residual add in the epilogue; $G$ is never materialised.

\subsection{Tap factorization}\label{sec:tap}
\begin{figure}[t]
\centering
\begin{tikzpicture}
\begin{axis}[width=\columnwidth, height=4.4cm,
  xlabel={residual layer $\ell$}, ylabel={factor},
  xmin=0.6, xmax=8.4, xtick={1,...,8}, ymin=0.95, ymax=2.1,
  legend style={font=\scriptsize, at={(0.02,0.98)}, anchor=north west, draw=none, fill=none},
  grid=major, grid style={black!10}, tick label style={font=\scriptsize}, label style={font=\small},
  ybar=0pt, bar width=7pt]
\addplot[fill=planc!45, draw=planc] coordinates
  {(1,1.030) (2,1.084) (3,1.192) (4,1.347) (5,1.564) (6,1.746) (7,1.881) (8,1.810)};
\addlegendentry{measured speedup, factorized vs fused}
\end{axis}
\begin{axis}[width=\columnwidth, height=4.4cm,
  xmin=0.6, xmax=8.4, ymin=0.95, ymax=2.1, axis lines=none,
  legend style={font=\scriptsize, at={(0.02,0.80)}, anchor=north west, draw=none, fill=none}]
\addplot[execc, thick, mark=*, mark size=1.5pt] coordinates
  {(1,1.08) (2,1.14) (3,1.24) (4,1.40) (5,1.59) (6,1.77) (7,1.90) (8,1.91)};
\addlegendentry{$n_\ell/n_{\ell-1}$ (plan, GEMM-row ratio)}
\end{axis}
\end{tikzpicture}
\caption{Per-layer speedup of tap factorization over the fused gather-GEMM
kernel (bars) and the row reduction $n_\ell/n_{\ell-1}$ of
\cref{eq:tapcost} (line). Accessibility tower, real 1000G chunks,
$N{=}6{,}404$.}
\label{fig:tapspeed}
\end{figure}
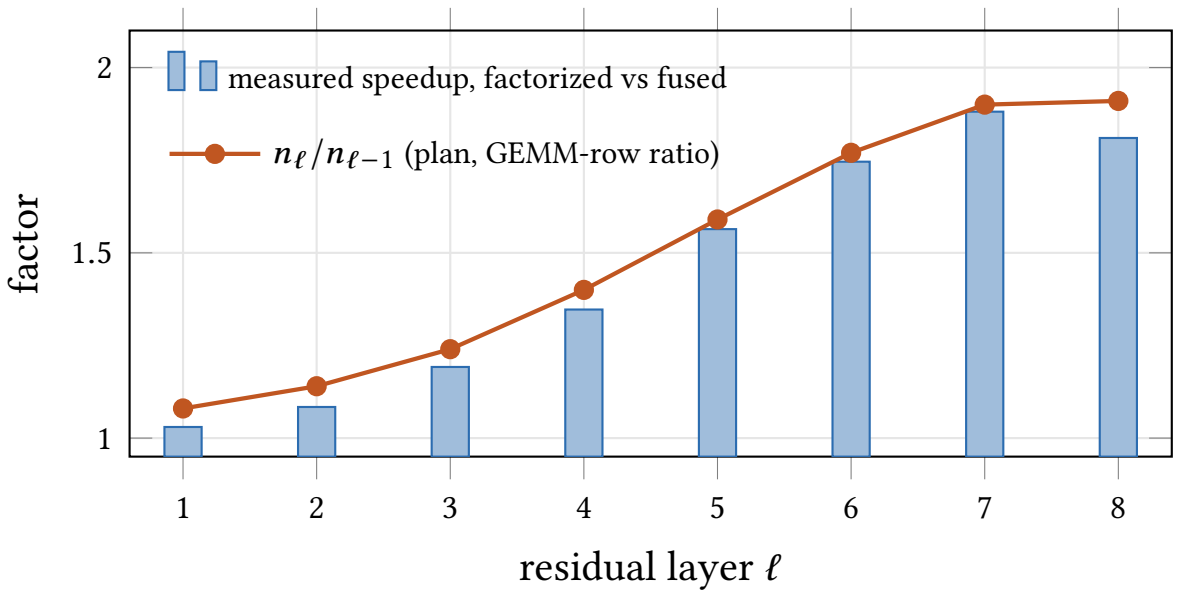

\Cref{eq:exec} costs one GEMM row per distinct \emph{context}. But the
pre-activation is linear in the three taps. Splitting
$\tilde W_\ell = [W^L_\ell;\,W^C_\ell;\,W^R_\ell]$ by tap,
\begin{equation}
  G[i]\,\tilde W_\ell = X_{\ell-1}[\lambda_i]\,W^L_\ell + X_{\ell-1}[c_i]\,W^C_\ell + X_{\ell-1}[\rho_i]\,W^R_\ell .\label{eq:linear}
\end{equation}
Each term depends on a single \emph{input} row, so it can be computed once
per input and shared by every context that reads that row. One dense GEMM
computes all three partial products of every input row,
\begin{equation}
  P = X_{\ell-1}\,\big[W^L_\ell \,\big|\, W^C_\ell \,\big|\, W^R_\ell\big]
  = \big[P^L \,\big|\, P^C \,\big|\, P^R\big]\;\in\mathbb{R}^{(n_{\ell-1}+1)\times 3C},\label{eq:P}
\end{equation}
and a memory-bound kernel forms each context by a gather-add:
\begin{equation}
  X_\ell[i] = X_{\ell-1}[c_i] + \mathrm{ReLU}\big(P^L[\lambda_i] + P^C[c_i] + P^R[\rho_i] + b_\ell\big).\label{eq:gatheradd}
\end{equation}
\Cref{fig:tap} contrasts the two forms. Per layer, the work moves from FLOPs
on contexts to FLOPs on inputs plus bytes on contexts:
\begin{align}
  \text{gather-GEMM:}&\quad 6C^2\,n_\ell \text{ FLOP},\label{eq:tapcost}\\
  \text{factorized:}&\quad 6C^2\,n_{\ell-1} \text{ FLOP} \;+\; 20C\,n_\ell \text{ bytes}.\nonumber
\end{align}
The GEMM shrinks by the ratio $n_\ell/n_{\ell-1}$, which bounds the speedup.
In a dense forward $n_\ell=n_{\ell-1}$ (one row per slot) and factorization
saves nothing. Under content IDs the ratio grows with depth, because each
layer widens the context and splits shared rows: on our data it rises from
1.08 at layer~1 to 1.91 at layer~8 (\cref{fig:tapspeed}), so the
factorization pays most where the work is. The result is exact up to
summation order.

We use \cref{eq:P,eq:gatheradd} when \cref{eq:rule} below favours it and $P$ fits a
memory budget (12\,GB), and the fused kernel of \cref{sec:exec} otherwise.
Rows are processed in blocks of $2^{19}$, so peak memory is about two tables
plus $P$.

\para{Factorization criterion for general kernels.} The construction holds for any
convolution with $k$ taps and $C_{\text{in}}\to C_{\text{out}}$ channels:
$P$ has $k$ column blocks and each context sums $k$ of them. Factorization
then trades FLOPs for traffic, because each context reads $kC_{\text{out}}$
values of $P$ instead of $kC_{\text{in}}$ inputs. We estimate both forms
with the GEMM rate $F$ and gather bandwidth $B$ achieved on the target GPU,
\begin{align}
  T_{\text{gg}} &= \tfrac{2nkC_{\text{in}}C_{\text{out}}}{F} + \tfrac{4n\,(2kC_{\text{in}}+C_{\text{out}})}{B},\label{eq:rule}\\
  T_{\text{fac}} &= \tfrac{2n_{\text{in}}kC_{\text{in}}C_{\text{out}}}{F} + \tfrac{4\,(n_{\text{in}}(C_{\text{in}}+kC_{\text{out}})+n(k{+}1)C_{\text{out}})}{B},\nonumber
\end{align}
with $n$ contexts and $n_{\text{in}}$ inputs, and factor a layer iff
$T_{\text{fac}}<T_{\text{gg}}$, with $F=45$\,TFLOP/s and $B=1.4$\,TB/s here. For
ChromBPNet ($k{=}3$, $C_{\text{in}}{=}C_{\text{out}}{=}512$) it reduces to
$n_\ell>1.04\,n_{\ell-1}$, which every residual layer of our data exceeds ($\ge1.08$). A narrow input layer, such as a one-hot or 4-channel
first convolution feeding 128 channels, stays unfactorized. A fused Triton
kernel computes the $k$-term gather-add in one pass.

\para{Numerical precision.} The plan is independent of arithmetic, so the same
tables run in TF32 (tensor-core products) or bf16 (bf16 tables and weights).
Both kernels accumulate in fp32 and add the residual in fp32 before
rounding the stored row.

\begin{figure}[t]
\centering
\resizebox{\columnwidth}{!}{% Tap factorization: fused gather-GEMM (a) vs one GEMM over distinct inputs + gather-add (b).
\begin{tikzpicture}[x=0.5cm, y=0.5cm, font=\scriptsize, >={Stealth[length=1.3mm]}]
\colorlet{tL}{planc!30}\colorlet{tC}{execc!30}\colorlet{tR}{green!50!black!25}
% ---------------------------------------------------------------- (a)
\node[anchor=west, font=\small\bfseries] at (-0.6,4.3) {(a) Gather-GEMM: one GEMM row per context};
\draw[fill=black!8] (0,0.6) rectangle (1,2.6);
\node at (0.5,1.6) {$X_{\ell-1}$};
\node[text=black!60] at (0.5,0.2) {$n_{\ell-1}$};
\draw[->, black!60] (1.2,1.6) -- node[above]{gather} (2.8,1.6);
\fill[tL] (3,0) rectangle (4,3.2); \fill[tC] (4,0) rectangle (5,3.2); \fill[tR] (5,0) rectangle (6,3.2);
\draw (3,0) rectangle (6,3.2); \draw[black!40] (4,0) -- (4,3.2) (5,0) -- (5,3.2);
\node at (3.5,3.55) {$\lambda$}; \node at (4.5,3.55) {$c$}; \node at (5.5,3.55) {$\rho$};
\node[text=black!60] at (4.5,-0.3) {$n_\ell\times 3C$};
\node at (6.6,1.6) {$\times$};
\fill[tL] (7.2,2.2) rectangle (8.2,3.2); \fill[tC] (7.2,1.2) rectangle (8.2,2.2); \fill[tR] (7.2,0.2) rectangle (8.2,1.2);
\draw (7.2,0.2) rectangle (8.2,3.2);
\node[text=black!60] at (7.7,-0.25) {$3C\times C$};
\node at (8.8,1.6) {$=$};
\draw[fill=execc!15] (9.4,0) rectangle (10.4,3.2);
\node at (9.9,1.6) {$X_\ell$};
\node[text=black!60] at (9.9,-0.3) {$n_\ell$};
\node[anchor=west, text=execc!80!black, font=\scriptsize\bfseries] at (11.0,1.6) {GEMM: $n_\ell$ rows};
% ---------------------------------------------------------------- (b)
\begin{scope}[yshift=-3.4cm]
\node[anchor=west, font=\small\bfseries] at (-0.6,4.3) {(b) Tap-factorized: one GEMM row per input};
\draw[fill=black!8] (0,0.6) rectangle (1,2.6);
\node at (0.5,1.6) {$X_{\ell-1}$};
\node[text=black!60] at (0.5,0.2) {$n_{\ell-1}$};
\node at (1.5,1.6) {$\times$};
\fill[tL] (2,1.1) rectangle (3,2.1); \fill[tC] (3,1.1) rectangle (4,2.1); \fill[tR] (4,1.1) rectangle (5,2.1);
\draw (2,1.1) rectangle (5,2.1);
\node at (2.5,2.45) {$W^L$}; \node at (3.5,2.45) {$W^C$}; \node at (4.5,2.45) {$W^R$};
\node[text=black!60] at (3.5,0.75) {$C\times 3C$};
\node at (5.5,1.6) {$=$};
\fill[tL] (6,0.6) rectangle (7,2.6); \fill[tC] (7,0.6) rectangle (8,2.6); \fill[tR] (8,0.6) rectangle (9,2.6);
\draw (6,0.6) rectangle (9,2.6); \draw[black!40] (7,0.6) -- (7,2.6) (8,0.6) -- (8,2.6);
\node at (7.5,2.95) {$P$};
\node[text=black!60] at (7.5,0.2) {$n_{\ell-1}$};
% three picked rows in P
\draw[very thick, planc] (6.05,2.2) -- (6.95,2.2);
\draw[very thick, execc] (7.05,1.0) -- (7.95,1.0);
\draw[very thick, green!40!black] (8.05,1.7) -- (8.95,1.7);
\draw[fill=execc!15] (10.6,0) rectangle (11.6,3.2);
\node at (11.1,2.6) {$X_\ell$};
\node[text=black!60] at (11.1,-0.3) {$n_\ell$};
\draw[very thick] (10.65,1.4) -- (11.55,1.4);
\draw[->, planc] (6.95,2.2) .. controls (9.6,2.6) .. (10.6,1.45);
\draw[->, execc] (7.95,1.0) .. controls (9.6,0.7) .. (10.6,1.35);
\draw[->, green!40!black] (8.95,1.7) -- (10.6,1.4);
\node[text=black!70] at (9.0,3.0) {gather-add};
\node[anchor=west, text=planc, font=\scriptsize\bfseries] at (12.2,2.1) {GEMM: $n_{\ell-1}$ rows};
\node[anchor=west, text=black!70, font=\scriptsize] at (12.2,1.1) {$+\,b$, ReLU,};
\node[anchor=west, text=black!70, font=\scriptsize] at (12.2,0.5) {$+\,X_{\ell-1}[c_i]$};
\end{scope}
\end{tikzpicture}}
\caption{One residual layer. (a) Gather-GEMM: each distinct context gathers
three input rows (\cref{eq:exec}). (b) Tap factorization: each distinct
input row is multiplied once (\cref{eq:P}), and each context adds three
rows of $P$ (\cref{eq:gatheradd}).}
\label{fig:tap}
\end{figure}
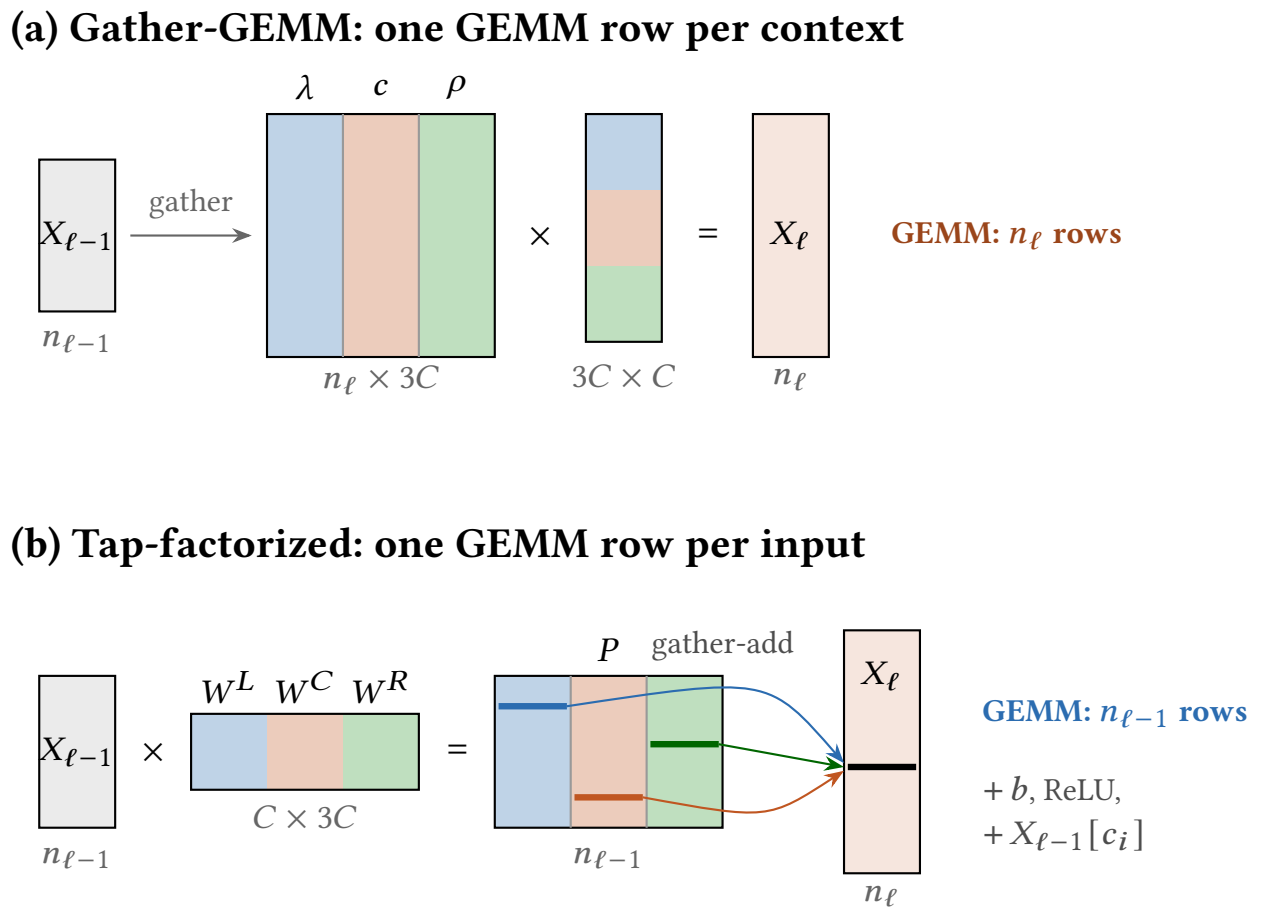

\subsection{Output heads}
Both heads are linear in $h_8$, so each distinct last-layer row is projected
before any per-window work. With profile filter $w_{\text{prof}}\in\mathbb{R}^{C\times J}$
($J{=}75$) and count weights $w_{\text{cnt}}\in\mathbb{R}^{C}$,
\begin{align}
  U &= X_8\,w_{\text{prof}},\qquad v = X_8\,w_{\text{cnt}},\label{eq:heads}\\
  \hat y_w[q] &= b + \textstyle\sum_{j=1}^{J} U\big[\ctx_8(q{+}j{-}38),\,j\big],\nonumber\\
  \hat c_w &= b' + \operatorname{mean}_{p\in\text{span}}\, v\big[\ctx_8(p)\big],\nonumber
\end{align}
for window $w$ and output position $q$.
These sums of scalars are the only per-window steps; none has a
$C\times C$ product. They run once per \emph{distinct} window, and every
timed run evaluates both heads for every distinct window. A haplotype
window then costs one index lookup.

\subsection{Extensions}
\para{Plan sharing across models.} Pass~1 is weight-free, so a chunk's plan serves every
fold and cell type; only Pass~2 repeats per model. The bias network's plan is
the first four layers of the accessibility plan.
\para{Training.} The gather's backward is a scatter-add. A context shared
by $k$ slots receives the sum of their gradients, which is exactly the dense
gradient.
\para{Chunking.} A chunk holds consecutive whole loci, up to 2{,}048 distinct
windows by default; a locus with more forms a chunk of its own. Tables are
discarded after each chunk. Sharing across loci happens only within a chunk:
loci 50\,kb apart (our s50 sample) share almost nothing, while at 1-kb spacing
neighbouring windows overlap by 1.1\,kb and share their overlapping contexts.
\para{Other architectures.}\label{sec:other} The construction applies to any chain of
local operators (convolution, pooling, crops, position-wise functions,
residual and skip sums). Pooled rows are shared when block boundaries align.
For non-local parts (flatten-to-dense heads, attention) we gather the shared
tower output and run them densely. For wide kernels (Pangolin, 41 taps) keys
are hashed to 64 bits and then verified exactly against the class
representative, falling back to exact pairing on mismatch. Positions that
cannot reach an output are not planned. Sharing stops at the first
non-local layer: a hybrid gains only when convolutions come \emph{before}
attention (Enformer, Borzoi), not when attention comes first and
convolutions follow (as in the STICI imputation model \cite{mowlaei2025stici}).
\para{Other workloads.} Content IDs need only a token sequence, so
genotype models apply unchanged, with alleles at a panel's markers as
tokens. Haplotypes in a reference panel or cohort share long blocks, so
their contexts repeat across inputs as they do in DNA windows.
Examples include HLA imputation from MHC markers with 1-D convolutions
(DEEP*HLA \cite{naito2021deephla}), convolutional local-ancestry inference
\cite{aguirre2020deeplai,oriolsabat2022salainet}, and selection scans whose
discriminators apply 1-D convolutions to each haplotype before pooling over
haplotypes \cite{wang2021pggan,riley2024discpggan}. We have not evaluated
these models.

%=====================================================================
\section{Cost Model}\label{sec:model}
%=====================================================================
\subsection{Plan size}
\begin{lemma}\label{lem:substr}
If $d_\ell\le r_{\ell-1}+1$ for all $\ell$, then for any two slots
\begin{equation}
  \ctx_\ell(p)=\ctx_\ell(p') \iff \bar x[p{-}r_\ell..p{+}r_\ell] = \bar x'[p'{-}r_\ell..p'{+}r_\ell],\label{eq:lemma}
\end{equation}
where $\bar x$ is the sentinel-padded input.
\end{lemma}
\begin{proof}[Proof sketch]
\emph{Interior.} The three inputs of layer $\ell$ read three intervals of
width $f_{\ell-1}=2r_{\ell-1}{+}1\ge d_\ell$ centred at $p-d_\ell$, $p$ and
$p+d_\ell$. They overlap or abut, so their union is one substring of width
$f_\ell$. Equal substrings give equal sub-substrings, hence by induction
equal IDs. Unequal substrings differ in one of the three sub-substrings,
hence in one input ID, hence in the key.
\emph{Edges.} An input centred outside the window has ID 0 by
\cref{eq:idl}, whatever in-window bases its interval reaches. The left
input is outside only if $p<d_\ell\le r_{\ell-1}{+}1$. The centre interval
then starts at or before base 0, so it covers every in-window base the
missing input would read, and the rest of the substring is sentinels. The
number of sentinels fixes the distance to the edge, so two slots with equal
padded substrings miss the same inputs. The right edge is symmetric.
\end{proof}
ChromBPNet satisfies the condition: by \cref{eq:rf},
$r_{\ell-1}+1=2^{\ell}+9$ exceeds $d_\ell=2^\ell$. The condition is needed at the
edges: with dilation 21 after a width-21 layer, an edge slot's ID ignores
bases that its padded substring contains. \Cref{eq:sound} still holds
there, so execution stays exact and \cref{eq:nell} becomes an upper bound.
Under the condition,
\begin{equation}
  n_\ell = \#\big\{\text{distinct padded } f_\ell\text{-mers in the chunk}\big\}:\label{eq:nell}
\end{equation}
plan size is a property of the data, not of the implementation.

\subsection{Predicting plan size from a VCF}
When a locus's windows are aligned to reference coordinates and differ by
SNVs, the $f_\ell$-mers at position $p$ of two haplotypes differ iff they
carry different alleles within $p\pm r_\ell$. Writing $H_\ell(p)$ for the
number of distinct local haplotypes in $[p{-}r_\ell,\,p{+}r_\ell]$,
\begin{equation}
  n_\ell \;\le\; \sum_{\text{loci}}\;\sum_{p=0}^{L-1} H_\ell(p).\label{eq:model}
\end{equation}
The only slack is identical substrings at different positions (repeats).
The right-hand side is also the row count of a cache keyed by position and
local alleles, so on aligned data such a cache and \sys{} do the same work
(\cref{sec:ablation}).
The baselines of \cref{eq:rows} follow from the same genotype matrix:
\begin{equation}
  M^{\text{cone}}_\ell = \sum_{\text{loci}}\Big(L + \sum_{w=1}^{D}\big|\{p : \exists a\in\mathrm{ALT}(w),\ |p-\mathrm{pos}(a)|\le r_\ell\}\big|\Big),\label{eq:conemodel}
\end{equation}
and $M^{\text{dedup}}_\ell=DL$ with $D$ the number of distinct genotype rows.
We compute $H_\ell$ by hashing: each variant gets a random 64-bit weight,
a haplotype's hash over an interval is the sum of the weights of the
alternative alleles it carries there (one subtraction of prefix sums over
variants), and $H_\ell(p)$ is the number of distinct hashes. The
whole chr6 sample takes 20\,s on 24 cores.

\subsection{Validation}
On the SNV-only 1000 Genomes chr6 sample (\cref{sec:setup}), \cref{eq:model}
matches the measured plans to within 0.6\% (\cref{tab:model}). The excess is
largest at layer~0 (4\% at $N{=}64$), where short repeats coincide.
\Cref{eq:conemodel} and the distinct-window counts are matched exactly up to
alleles dropped for overlap (20 of 211{,}810 windows).

\begin{table}[t]
\centering\small
\caption{Predicted / measured plan rows over the residual layers (SNV-only chr6 sample).}
\label{tab:model}
\begin{tabular}{@{}r c c r@{}}
\toprule
$N$ & \sys{} & ref.\ cone & distinct windows (pred / meas)\\
\midrule
64 & 1.0058 & 1.0000 & 33{,}068 / 33{,}068\\
1{,}024 & 1.0025 & 1.0000 & 108{,}209 / 108{,}205\\
6{,}404 & 1.0016 & 1.0001 & 211{,}830 / 211{,}810\\
\bottomrule
\end{tabular}
\end{table}

\subsection{Run-time model}
Pass~2 is a fixed sequence of large gathers and GEMMs, so its time is linear
in rows:
\begin{equation}
  T_{\text{exec}} \approx \tau \sum_{\ell=1}^{8} n_\ell .\label{eq:time}
\end{equation}
With the fused gather-GEMM kernel, $\tau=39$--43\,ns per residual context row
of the accessibility tower (bias network and heads included) over all our
cohort runs (both data sets, $N$ from 64 to 6{,}404), for \sys{} and both
reference plans alike. A cuDNN forward over distinct windows costs 60--62\,ns
per row, so the gather-GEMM formulation loses nothing per row to a tuned
convolution library. With tap factorization the GEMM term follows
$\sum_\ell n_{\ell-1}$ instead (\cref{eq:tapcost}); \sys{} then costs
27--34\,ns per context row, against 34--40\,ns for the reference plans,
whose tables grow more slowly with depth and so gain less from factorization.

Rows are predicted more tightly than seconds, because the time per row
drifts with cohort size. As a held-out test we fit
$T_{\text{exec}}=a+\tau\sum_\ell n_\ell$ on the SNV sample at $N{=}64$ and
$N{=}1{,}024$, with rows predicted from the VCF, and predict $N{=}6{,}404$.
The prediction is 11.8\,s for \sys{} against 11.4--11.7\,s measured over
three runs (0.9--3.6\% high), and 34.7\,s for the reference cone against
34.4--35.3\,s (within 1.6\%). This covers execution on one data set and
one GPU; $a$ and $\tau$ must be measured for each kernel and GPU.

\subsection{Scaling with cohort size}
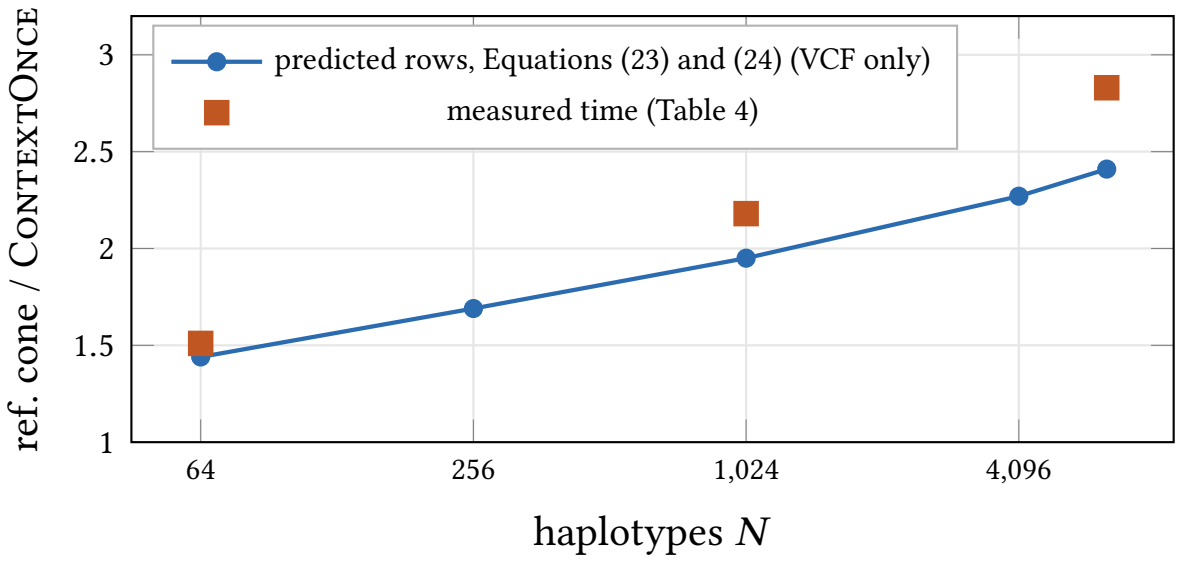
\begin{figure}[t]
\centering
\begin{tikzpicture}
\begin{semilogxaxis}[width=\columnwidth, height=4.4cm,
  xlabel={haplotypes $N$}, ylabel={ref.\ cone / \sys{}},
  xmin=45, xmax=9000, ymin=1, ymax=3.2, log basis x=2,
  xtick={64,256,1024,4096}, xticklabels={64,256,1{,}024,4{,}096},
  legend style={font=\scriptsize, at={(0.02,0.98)}, anchor=north west, draw=black!30, fill=white},
  grid=major, grid style={black!10}, tick label style={font=\scriptsize}, label style={font=\small}]
\addplot[planc, thick, mark=*, mark size=1.4pt] coordinates
  {(64,1.44) (256,1.69) (1024,1.95) (4096,2.27) (6404,2.41)};
\addlegendentry{predicted rows, \cref{eq:model,eq:conemodel} (VCF only)}
\addplot[execc, only marks, mark=square*, mark size=2.2pt] coordinates
  {(64,1.51) (1024,2.18) (6404,2.83)};
\addlegendentry{measured time (\cref{tab:ablation})}
\end{semilogxaxis}
\end{tikzpicture}
\caption{Reference-cone-to-\sys{} ratio against cohort size, SNV-only chr6
s50: rows predicted from genotypes, and measured end-to-end time on
identical kernels.}
\label{fig:predict}
\end{figure}

By \cref{eq:model}, \sys{}'s work grows with the number of distinct
\emph{local} haplotypes, which grows more slowly than the number of distinct
whole windows. On the SNV-only sample, the predicted dedup-to-\sys{} row
ratio rises from 4.3 to 8.5 between 64 and 6{,}404 haplotypes, and the
reference-cone-to-\sys{} ratio from 1.4 to 2.4. \Cref{fig:predict} shows
that the predicted row ratio also predicts the measured time ratio, which
is slightly higher because tap factorization lowers \sys{}'s cost per row
more (\cref{eq:time}). Because
the model needs only genotypes, it can estimate the benefit for larger
cohorts before running any model.

%=====================================================================
\section{Evaluation}\label{sec:eval}
%=====================================================================
\subsection{Experimental setup}\label{sec:setup}
\para{Data.} 1000 Genomes high-coverage phased chr6
\cite{byrska2022kg} (3{,}202 samples, 6{,}404 haplotypes), with loci every
1\,kb on GRCh38 (170{,}797 loci, 1.09B windows, 14.0M distinct). Unless noted,
we use every 50th locus (``s50'': 3{,}415 loci, 21.9M windows, 284{,}856
distinct) and nested random haplotype subsets for smaller $N$. An SNV-only
version drops indels (211{,}810 distinct windows); it is the best case for
reference-cone methods. HPRC v2.1 chr6 \cite{liao2023hprc} (464 haplotypes)
is read directly from the pangenome graph.
\para{Models.} ENCODE GM12878 ChromBPNet (ENCFF142IOR, fold 0, via
bpnet-lite); 20 models for the multi-model test (4 experiments $\times$ 5
folds); published weights for the other architectures.
\para{Baselines.} \emph{Dense}: stock forward of every window, batch
128, tail batches padded. This is also what the tangermeme toolkit
\cite{schreiber2025tangermeme} does for variant effects and mutagenesis:
its \texttt{predict} runs at the same rate (1{,}071--1{,}087 against
1{,}066--1{,}080 windows/s on 16{,}384 s50 windows) with identical counts. \emph{Window dedup}: the same on distinct windows.
We also tuned this forward: over batch sizes 128--1{,}024, eager,
\texttt{torch.compile} \cite{ansel2024pytorch2} (max-autotune) and compile with CUDA graphs, the best
is \texttt{torch.compile} at any batch size, 1.13$\times$, 1.29$\times$ and
1.23$\times$ faster than eager in fp32, TF32 and bf16. All dedup results on ChromBPNet use it (``tuned''); \cref{tab:models}
reports both forwards for every model.
\emph{Reference cone}: our engine with a plan that computes each locus's
reference window in full and, per distinct window, only slots whose receptive
field differs from the reference, never shared across windows. This is the
fastISM/Krypton scheme on identical kernels, so the comparison isolates the
plan. \emph{Ideal reference}: an upper bound on the \emph{rows} any reference-based method
can avoid, with any alignment, including indel-aware ones (its lookups make it
slightly slower than the plain cone when alignment is trivial, as on SNV data). A slot is free if its
receptive-field content occurs \emph{anywhere} in a reference window of the
chunk, at any offset; otherwise it is computed for that slot alone. \emph{Allele-keyed cache}: an ideal cohort-level memo of cones. A slot is
shared by every window of the chunk whose slot has the same reference anchor
(its reference coordinate, plus an offset inside insertions, recorded by the
window builder) and the same receptive-field content, across windows and
neighbouring loci. A cache keyed by position and carried alleles can share
no more, since equal keys imply equal content. All
\sys{} and baseline times include planning.
\para{Platform.} NVIDIA RTX PRO 6000 Blackwell (96\,GB), fp32 with TF32
disabled, PyTorch; 32-core host. The machine is shared, so we checked load
before runs (final timings: load average below 5, no other GPU jobs) and
interleaved A/B arms. GPU timings use the fused, tap-factorized engine
(\cref{sec:time}), fp32 unless noted; the training, CPU and
dense-variant-scoring results were measured with the unfused engine.
\para{Timing harnesses.} Two harnesses time \sys{}. The \emph{ablation
harness} (\cref{tab:ablation,tab:biobank}, \cref{fig:scaling}) times
planning and execution of every plan in one process, with windows already
in memory. The \emph{command-line tool} (\cref{tab:prec,tab:full},
\cref{fig:breakdown}, \cref{sec:time}) also reads windows from disk and
scatters outputs to haplotypes. At $N{=}6{,}404$ the same engine therefore
takes 15.2--15.4\,s in the first and 15.9--16.5\,s in the second; the
stated run-to-run agreement is within one harness and GPU. The machine's
second GPU, same model, runs \sys{} 3\% slower (15.7\,s). Like the
stock model, every plan computes all $L$ positions of every layer; none
skips positions that cannot reach an output.

\subsection{Exactness}
All outputs match the stock model to fp32 rounding (\cref{tab:exact}),
including every one of the 21.9M s50 counts and every published model of \cref{tab:models} on the final
engine (max relative error $\le5.0\times10^{-6}$), except Enformer at
$3.8\times10^{-5}$. The stock
Enformer itself varies by $1.3\times10^{-5}$ when only the batch size
changes, and its 11 attention layers amplify rounding.

\begin{table}[t]
\centering\small
\caption{Maximum relative error against the stock model.}
\label{tab:exact}
\begin{tabular}{@{}l r@{}}
\toprule
check & error\\
\midrule
profiles and counts, 50 HPRC loci & $3\times10^{-7}$\\
all 21.9M counts, 1000G s50 & $2.1\times10^{-7}$\\
20 models, one plan & $4.7\times10^{-7}$\\
training gradients (worst tensor) & $9.4\times10^{-6}$\\
\sys{} vs both reference baselines & $1.4\times10^{-7}$\\
\bottomrule
\end{tabular}
\end{table}

\subsection{Cross-input reuse versus reference cones}\label{sec:ablation}
\Cref{tab:ablation} is the central result. On real haplotypes, the best
reference-based plan (ideal reference) is 4.8$\times$ faster than tuned window
dedup: this is the known idea, granted perfect alignment. Content IDs are a
further 3.4$\times$ faster (16.3$\times$ in total), and that second factor grows
with $N$ (1.70, 2.59, 3.40$\times$). On SNV-only data, where alignment is
trivial and both reference baselines compute the same rows, the gain is
2.8$\times$. A stronger reference is each locus's most common haplotype
instead of GRCh38 (last two rows): it lowers the baselines' times by 4--14\%, and
\sys{} is still 3.1$\times$ (real) and 2.5$\times$ (SNV) faster. Tap factorization widens the gap (without it: 2.42$\times$ on real and
1.99$\times$ on SNV data at $N{=}6{,}404$), because it profits from the small input tables that content
IDs produce. What
remains is sharing among non-reference haplotypes: a variant carried by many
distinct windows has its cone computed once. Time follows rows.

The gain over window dedup mixes plan and kernels, so we also ran dedup as
a plan on \sys{}'s kernels: every distinct window in full, nothing shared.
At $N{=}6{,}404$ it takes 208.7\,s on real and 155.2\,s on SNV data, 1.19$\times$
faster than the \texttt{torch.compile} forward on both. Of the 15.6$\times$ over
tuned dedup on real data (\cref{tab:prec}), 1.19$\times$ is therefore kernels and 13.1$\times$
is the plan. The plan's share exceeds its row
ratio (9.1$\times$) because factorization lowers the cost
per row only when inputs are fewer than contexts, which sharing
produces and a dedup plan does not.

A second chromosome gives the same picture. On chr20 (1{,}288 loci, 8.2M
windows, 125{,}087 distinct) at $N{=}6{,}404$, \sys{} takes 6.2\,s and is
3.5$\times$ faster than the best reference plan (chr6: 3.4$\times$), on
2.95$\times$ fewer rows (2.82$\times$). Against dedup on its own kernels,
with both at 512-window chunks in one process, it is 13.5$\times$ faster
(chr6: 12.8$\times$).

The allele-keyed cache shows where this gain lives. Given exact anchors it
computes only 0.1--0.7\% more rows than \sys{}, the slack of
\cref{eq:model}: identical content at different positions. It runs
3--7\% slower (at $N{=}6{,}404$, 1.061--1.069$\times$ over three runs, well
above the run-to-run spread), almost all of it in planning, where it needs one more sort
per layer. So the 3.4$\times$ is the value of sharing across windows, not of
content IDs over every possible cache. What content IDs add is that they
reach this optimum from sequence alone. The allele-keyed cache needs every
slot's reference anchor, which in turn needs normalised variants and a
window builder that tracks alignment through indels. \sys{} needs neither,
and the same planner runs unchanged on windows read from a pangenome graph
(HPRC), where no VCF exists.

\begin{table}[t]
\centering\small
\caption{Four plans on the same kernels, 1000G chr6 s50, one model
(seconds). ``vs best'' and rows compare \sys{} with the faster per-window
reference plan. Allele: ideal allele-keyed cache, relative to \sys{}.
Dedup: tuned window dedup, separate runs. Three runs at $N{=}6{,}404$ agree
within 1.5\% (real) and 2.6\% (SNV). $^\ddagger$Reference: each locus's
most common haplotype (second GPU).}
\label{tab:ablation}
\setlength{\tabcolsep}{2.5pt}
\resizebox{\columnwidth}{!}{%
\begin{tabular}{@{}l r r r r r r r r r@{}}
\toprule
 & & & \multicolumn{2}{c}{per window} & & & & \multicolumn{2}{c}{allele-keyed}\\
\cmidrule(lr){4-5}\cmidrule(l){9-10}
data & $N$ & dedup & cone & ideal ref. & \sys{} & vs best & rows & time & rows\\
\midrule
real & 64 & 34.5 & 12.1 & 9.0 & 5.3 & 1.70$\times$ & 1.55 & 1.04 & 1.007\\
real & 1{,}024 & 123.9 & 36.2 & 25.3 & 9.8 & 2.59$\times$ & 2.23 & 1.05 & 1.005\\
real & 6{,}404 & 247.4 & 74.8 & 51.7 & 15.2 & \textbf{3.40$\times$} & 2.82 & 1.07 & 1.005\\
SNV & 64 & 28.4 & 7.0 & 7.1 & 4.6 & 1.51$\times$ & 1.44 & 1.03 & 1.005\\
SNV & 1{,}024 & 92.9 & 18.3 & 18.9 & 8.4 & 2.18$\times$ & 1.96 & 1.05 & 1.002\\
SNV & 6{,}404 & 184.8 & 35.8 & 36.8 & 12.7 & \textbf{2.83$\times$} & 2.42 & 1.06 & 1.001\\
\addlinespace
real$^\ddagger$ & 6{,}404 & 247.4 & 71.6 & 49.1 & 15.7 & 3.13$\times$ & 2.61 & -- & --\\
SNV$^\ddagger$ & 6{,}404 & 184.8 & 30.8 & 31.5 & 12.2 & 2.53$\times$ & 2.22 & -- & --\\
\bottomrule
\end{tabular}}
\end{table}

\subsection{Whole-chromosome inference}
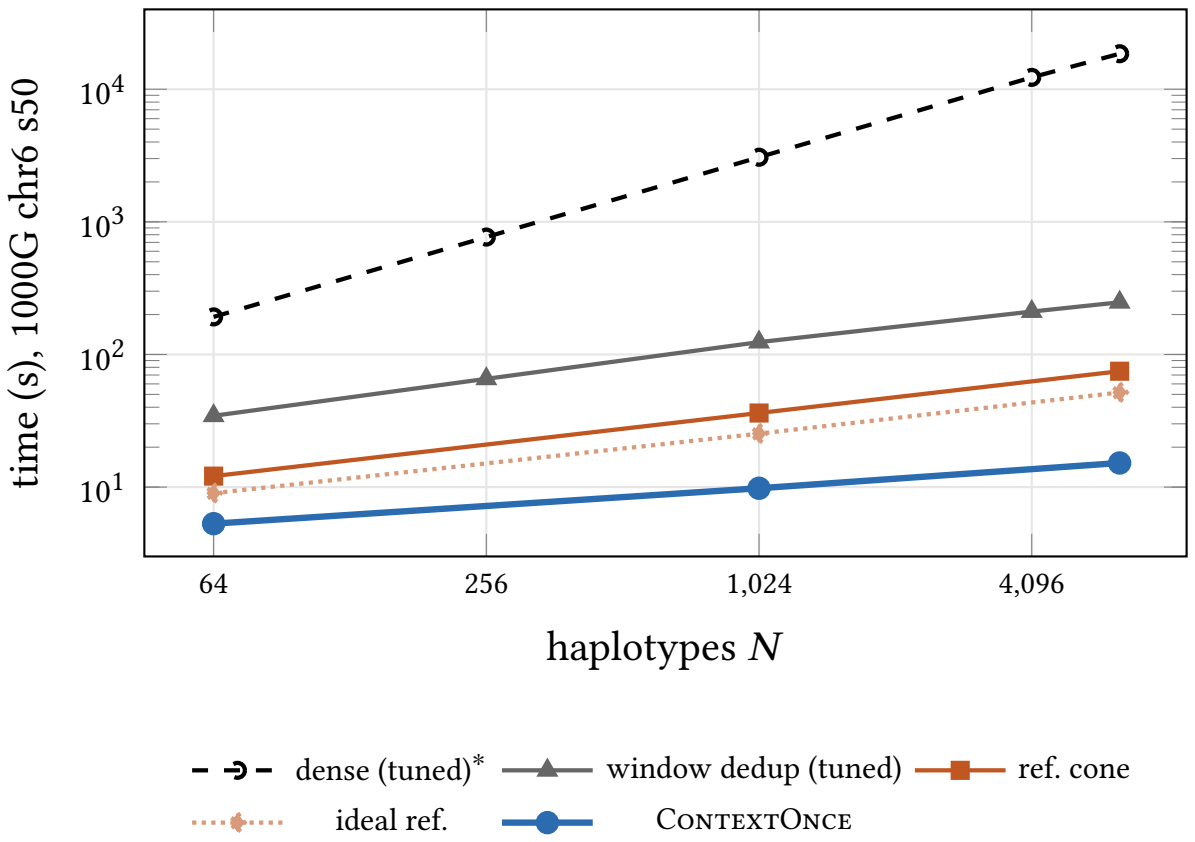
\begin{figure}[t]
\centering
\begin{tikzpicture}
\begin{loglogaxis}[width=\columnwidth, height=5.2cm,
  xlabel={haplotypes $N$}, ylabel={time (s), 1000G chr6 s50},
  xmin=45, xmax=9000, ymin=3, ymax=4e4, log basis x=2, ytick={10,100,1000,10000},
  xtick={64,256,1024,4096}, xticklabels={64,256,1{,}024,4{,}096},
  legend style={font=\scriptsize, at={(0.5,-0.32)}, anchor=north, draw=none}, legend columns=3,
  grid=major, grid style={black!10}, tick label style={font=\scriptsize}, label style={font=\small}]
\addplot[black, dashed, thick, mark=o, mark size=1.4pt] coordinates
  {(64,192.0) (256,768) (1024,3071) (4096,12285) (6404,18522)};
\addlegendentry{dense (tuned)$^*$}
\addplot[black!60, thick, mark=triangle*, mark size=1.6pt] coordinates
  {(64,34.5) (256,65.5) (1024,123.9) (4096,210.6) (6404,247.4)};
\addlegendentry{window dedup (tuned)}
\addplot[execc, thick, mark=square*, mark size=1.4pt] coordinates
  {(64,12.1) (1024,36.2) (6404,74.8)};
\addlegendentry{ref.\ cone}
\addplot[execc!60, thick, densely dotted, mark=diamond*, mark size=1.8pt] coordinates
  {(64,9.0) (1024,25.3) (6404,51.7)};
\addlegendentry{ideal ref.}
\addplot[planc, very thick, mark=*, mark size=1.6pt] coordinates
  {(64,5.3) (1024,9.8) (6404,15.2)};
\addlegendentry{\sys{}}
\end{loglogaxis}
\end{tikzpicture}
\caption{Time against cohort size, real haplotypes, one model. The
allele-keyed cache (within 7\% of \sys{}) is omitted. $^*$Dense measured
at $N{=}64$ and $N{=}6{,}404$, linear in between.}
\label{fig:scaling}
\end{figure}

\Cref{fig:scaling} shows time against cohort size.
Dense time grows linearly in $N$ (tuned: 1{,}139 windows/s at $N{=}64$,
1{,}181 at $N{=}6{,}404$). At $N{=}6{,}404$ the s50 sample takes
18{,}522\,s (5.1\,h, measured) dense, against 15.9\,s for \sys{} (1{,}165$\times$;
tuned window dedup 247.4\,s, 15.6$\times$). On all of chr6 (\cref{tab:full}), \sys{}
scores every haplotype at every locus in 9.7 minutes on one GPU for 1000
Genomes and 5.6 minutes for HPRC. End to end, including converting the VCF
and building the windows (or extracting them from the pangenome graph) and
writing the outputs, the whole chromosome takes 10.9 minutes (1000G) and
6.0 minutes (HPRC). Window building groups each locus's haplotypes by a
hash of the variants that can reach its window (verified exactly) and
writes each distinct window once; from the graph, path lines are processed
in parallel from a memory-mapped GFA. This takes 34 and 22\,s, against
193 and 150\,s for our first implementation. Chunks are independent, so two
GPUs each take a contiguous half of the loci, balanced by distinct windows:
the \sys{} stage scales 1.89 and 1.98$\times$, with bit-identical outputs,
and end to end takes 6.4 and 3.2 minutes. The output is the predicted log
count of every window, written as a dense loci $\times$ haplotypes fp32
matrix (4.4\,GB for 1000 Genomes). Profiles are computed for every
distinct window but not written in these runs: expanded per haplotype they
would take 4.4\,TB, so the tool saves them once per distinct window with
the window index when asked.

\begin{table}[t]
\centering\small
\caption{Whole chr6, one model (seconds). Build: VCF conversion and window
building with 24 processes (1000G), or window extraction from the GFA with
16 threads (HPRC). \sys{}: whole process, including model loading and
writing counts. E2E: build plus \sys{} on 2 GPUs. Dedup and dense (tuned)
extrapolated from their s50 rates at $N{=}6{,}404$.}
\label{tab:full}
\setlength{\tabcolsep}{2pt}
\begin{tabular}{@{}l r r r r r r r@{}}
\toprule
cohort & windows & build & 1 GPU & 2 GPUs & E2E & dedup & dense\\
\midrule
HPRC, 464 & 78.2M & 22 & 337 & 170 & 192 & ${\sim}$1.5\,h & ${\sim}$18\,h\\
1000G, 6{,}404 & 1.09B & 75 & 580 & 307 & 382 & ${\sim}$3.4\,h & ${\sim}$11\,d\\
\bottomrule
\end{tabular}
\end{table}

\subsection{Reduced precision}\label{sec:prec}
Tensor cores make dense GEMMs faster, so the share of time that content IDs
remove could shrink. \Cref{tab:prec} repeats the main comparison in TF32
and bf16 against the tuned window dedup at the same precision. \sys{} stays
10.8--11.3$\times$ faster than tuned dedup and 2.65--2.87$\times$ faster than
the best reference plan. bf16 also halves \sys{}'s peak memory (15.6 to
7.9\,GB). Exactness becomes ``no worse than the stock model at that
precision'': in bf16 \sys{}'s counts are 5$\times$ closer to fp32 than the
stock bf16 forward, because \sys{} accumulates the residual in fp32.

\begin{table}[t]
\centering\small
\caption{Reduced precision, 1000G chr6 s50, $N{=}6{,}404$, one model
(seconds). Errors: maximum relative count error against the fp32 stock
model on 20 random loci.}
\label{tab:prec}
\setlength{\tabcolsep}{2.5pt}
\resizebox{\columnwidth}{!}{%
\begin{tabular}{@{}l r r r r r r@{}}
\toprule
prec. & \sys{} & dedup & speedup & vs best ref. & err.\ \sys{} & err.\ stock\\
\midrule
fp32 & 15.9 & 247.4 & 15.6$\times$ & 3.39$\times$ & $2.4\times10^{-7}$ & 0 (ref.)\\
TF32 & 9.9 & 112.3 & 11.3$\times$ & 2.87$\times$ & $8.5\times10^{-5}$ & $8.7\times10^{-5}$\\
bf16 & 6.7 & 72.1 & 10.8$\times$ & 2.65$\times$ & $8.0\times10^{-4}$ & $3.7\times10^{-3}$\\
\bottomrule
\end{tabular}}
\end{table}

\subsection{Biobank-scale cohorts}\label{sec:biobank}
Cohorts larger than 1000 Genomes are not public at haplotype resolution, so
we simulate them with a standard population-genetics model that generates
realistic haplotypes, including the many rare variants of large samples. Each of 683 chr6 loci (every 250\,kb) gets an independent
coalescent simulation (msprime \cite{baumdicker2022msprime}) of its 2{,}114-bp window under stdpopsim's \cite{adrion2020stdpopsim}
\texttt{OutOfAfrica\_2T12} model \cite{tennessen2012evolution}, which has
the recent explosive growth that produces the rare-variant excess of large
samples, with 1000 Genomes' African share (26\%). SNVs are placed on the real
reference. As in the 1000 Genomes panel, alleles seen once are dropped. We
scale the mutation rate by 2.82 so that $N{=}6{,}404$ matches the real
panel's density on these loci (46 SNVs per window). The simulated cohort
then has 16\% fewer distinct windows than the real one and similar ratios
between methods (\cref{tab:biobank}).

From 6{,}404 to 409{,}600 haplotypes the windows grow 64$\times$, distinct
windows 9$\times$, and \sys{}'s time 7$\times$. Its advantage grows with
$N$: 17.0$\times$ over tuned dedup and 3.00$\times$ over the best reference
plan at $N{=}409{,}600$, where dense would take about 2.7 days (280M
windows) against 16.3\,s. The VCF-only cost model predicts the plan to
within 0.14\% at every size, and exactly for the reference cone, so it
can size a biobank run before any model is run. Dropping singletons does
not flatter these ratios. With singletons kept at $N{=}409{,}600$ (42\%
more variants, 35\% more distinct windows), \sys{} takes 22.7\,s and is
2.95$\times$ faster than the best reference plan and 16.8$\times$ faster
than tuned dedup.

\begin{table}[t]
\centering\small
\caption{Real and simulated cohorts, 683 chr6 loci, SNVs, one model
(seconds). ``pred.'': predicted / measured rows of \sys{}.}
\label{tab:biobank}
\setlength{\tabcolsep}{2pt}
\resizebox{\columnwidth}{!}{%
\begin{tabular}{@{}l r r r r r r r r@{}}
\toprule
cohort & windows & distinct & \sys{} & cone & ideal & dedup & vs best & pred.\\
\midrule
real 6{,}404 & 4.4M & 40{,}128 & 2.4 & 6.2 & 6.4 & 34.8 & 2.62$\times$ & 1.0014\\
sim 6{,}404 & 4.4M & 33{,}896 & 2.3 & 5.5 & 5.7 & 29.1 & 2.44$\times$ & 1.0012\\
sim 25{,}600 & 17.5M & 72{,}953 & 4.2 & 11.4 & 11.7 & 63.6 & 2.68$\times$ & 1.0006\\
sim 102{,}400 & 69.9M & 161{,}205 & 8.7 & 25.1 & 25.8 & 141.5 & 2.89$\times$ & 1.0003\\
sim 409{,}600 & 280M & 315{,}047 & 16.3 & 49.0 & 50.4 & 278.0 & \textbf{3.00$\times$} & 1.0002\\
\bottomrule
\end{tabular}}
\end{table}

\subsection{Time breakdown}\label{sec:time}
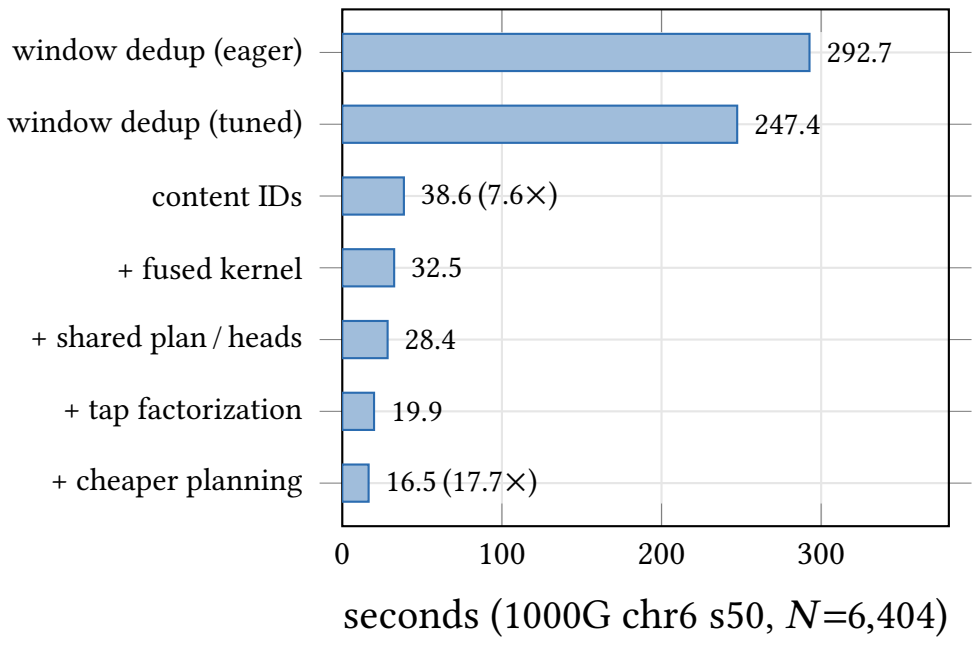
\begin{figure}[t]
\centering
\begin{tikzpicture}
\begin{axis}[xbar, width=0.66\columnwidth, height=5.0cm, bar width=7pt,
  xlabel={seconds (1000G chr6 s50, $N{=}6{,}404$)}, xmin=0, xmax=380,
  symbolic y coords={dedup,tuned,ids,fused,shared,factor,plan}, ytick=data, y dir=reverse,
  yticklabels={window dedup (eager), window dedup (tuned), content IDs, + fused kernel, + shared plan\,/\,heads, + tap factorization, + cheaper planning},
  y tick label style={font=\scriptsize}, tick label style={font=\scriptsize}, label style={font=\small},
  nodes near coords, nodes near coords align={horizontal}, nodes near coords style={font=\scriptsize, anchor=west}, point meta=explicit symbolic,
  enlarge y limits=0.1, grid=major, grid style={black!10}]
\addplot[fill=planc!45, draw=planc] coordinates
  {(292.7,dedup)[292.7] (247.4,tuned)[247.4] (38.6,ids)[38.6\,(7.6$\times$)] (32.5,fused)[32.5] (28.4,shared)[28.4] (19.9,factor)[19.9] (16.5,plan)[16.5\,(17.7$\times$)]};
\end{axis}
\end{tikzpicture}
\caption{Cumulative effect of each technique, one model, fp32. \sys{} is
15.0$\times$ faster than tuned dedup in this sweep (15.6$\times$ in
\cref{tab:prec}).}
\label{fig:breakdown}
\end{figure}

\Cref{fig:breakdown} adds the techniques one at a time, each measured with
the engine at the commit that introduced it (s50, $N{=}6{,}404$, best of two
runs, repeats within 4\%). Content IDs give the largest step (7.6$\times$);
the fused kernel, the shared plan and scalar heads, tap factorization and
cheaper planning add 1.19, 1.14, 1.43 and 1.21$\times$. The rest of this
section explains each.

Profiling the unfused execution pass on 20 s50 chunks ($N{=}6{,}404$): GEMMs are
52\% of execution at 53.6\,TFLOP/s, the cuBLAS fp32 ceiling on this card
(53--54\,TFLOP/s for an $8192^3$ SGEMM); the gathers take 16\%, the
bias/ReLU/residual pass 24\%, and the heads 8\%. Planning adds about 15\%.
The fused kernel removes the separate gather and epilogue passes. It runs the
residual layers 1.41$\times$ faster than gather + cuBLAS + epilogue (1.40--1.47$\times$
per layer; 45.7\,TFLOP/s of useful work including the gathers). Three
further exact changes remove most of the rest. (i) The bias network's plan is
the first four layers of the accessibility plan (same first convolution and
dilations), so one plan serves both. (ii) The count head is linear, so each
distinct row is projected to a scalar before the per-window average, as for
the profile head. (iii) When all IDs fit in 21 bits, a triple packs exactly
into one 63-bit key, halving the sorts. End to end (\cref{fig:breakdown}), the
fused kernel and these changes take \sys{} from 38.6\,s to 28.4\,s (1.36$\times$),
and peak memory from 20.7 to 13.2\,GB. All 21.9M counts stay within
$2.1\times10^{-7}$ of the unfused engine. The fused layer is now 76\% of GPU time. A 3$\times$TF32
tensor-core variant was slower and less accurate on this GPU.

Tap factorization then runs the residual layers 1.70$\times$ faster than the
fused kernel (\cref{fig:tapspeed}: 1.03$\times$ at layer~1, where $n_1/n_0=1.08$, rising to
1.8--1.9$\times$ at layers 7--8, where $n_\ell/n_{\ell-1}\approx1.9$). End to end
at $N{=}6{,}404$, \sys{} drops from 28.4\,s to 19.9\,s (1.43$\times$). Peak memory rises from 13.2 to 20.4\,GB for $P$. All
21.9M s50 counts stay within $2.1\times10^{-7}$ of the unfused engine, and all
1.09B whole-chr6 counts within $2.7\times10^{-7}$ of the fused engine.

Planning was then 21--28\% of the total. A profile showed that sorting is
only 3.5 of its 28\,ms per 2{,}048-window chunk; the rest built two large
temporaries, the $D\times L\times21$ layer-0 bases (0.7\,GB) and the profile
head's $D\times1{,}000\times75$ index (1.2\,GB). Computing \cref{eq:k0} by
doubling, reading the head span directly (\cref{eq:heads}) and uploading
windows as bytes bring Pass~1 to 10.8\,ms per chunk with identical plans.
At $N{=}6{,}404$, \sys{} drops from 19.9 to 16.5\,s (1.21$\times$) and peak memory from 20.4
to 15.6\,GB. Planning is now 8--12\% of the total. We apply the same changes
to both reference planners, which also plan both towers at once, so
\cref{tab:ablation} compares equally tuned plans. Overlapping the next chunk's
planning with execution on a second CUDA stream did not help, because
execution keeps the GPU busy.

\subsection{Memory footprint}
\sys{} keeps two activation tables and the partial-product table $P$ per chunk, so its peak memory is set by
the chunk size, not by $N$ (\cref{tab:mem}; 10{,}000 consecutive chr6 loci at
full density, 64.0M windows, 1.0M distinct). Execution time is the same for
chunk size up to 4{,}096, so smaller chunks lose no sharing even though neighbouring
loci overlap. Chunks of 1{,}024--2{,}048 distinct windows are fastest; our
default of 2{,}048 needs 10.4\,GB and 1{,}024 needs 6.0\,GB. At 8{,}192 the
deep layers' $P$ exceeds the 12\,GB budget and falls back to the fused
kernel. Window dedup needs 2.3\,GB at batch 128 but takes 1{,}013\,s,
27$\times$ longer. Chunks hold whole loci, so the most diverse
locus sets a floor (2{,}344 distinct windows here; 4{,}447 on all of chr6).

\begin{table}[t]
\centering\small
\caption{Chunk size vs time and peak GPU memory, one model, best of two runs.}
\label{tab:mem}
\begin{tabular}{@{}r r r r@{}}
\toprule
chunk (distinct windows) & plan (s) & total (s) & peak (GB)\\
\midrule
512 & 7.5 & 42.1 & 6.0\\
1{,}024 & 5.6 & 38.6 & 6.0\\
2{,}048 & 5.0 & 37.2 & 10.4\\
4{,}096 & 7.1 & 39.6 & 20.0\\
8{,}192 & 10.0 & 58.2 & 27.6\\
window dedup & -- & 1{,}012.8 & 2.3\\
\bottomrule
\end{tabular}
\end{table}

\subsection{Plan sharing and CPU execution}
With 20 ChromBPNet models on HPRC s50, one 0.7\,s plan serves all of them.
Each model then takes 9.1\,s against 128.4\,s for window dedup (14.1$\times$). On
32 CPU threads, \sys{} is 3.6--4.7$\times$ faster than window dedup, so the
method does not depend on GPU features.

\subsection{Training}
On the unfused engine, one training step over all haplotypes of a batch of loci is 4.7--7.6$\times$
faster than window dedup and 55--468$\times$ faster than dense. It uses
2--5$\times$ less memory (4--26\,GB against 19--63\,GB), because only distinct
contexts keep activations for the backward pass. This requires batches
grouped by locus; we have not measured whether such batches train as well as
random ones.

\subsection{Generality across architectures}
\Cref{tab:models} runs the models of \cref{tab:survey}, and ProCapNet
\cite{cochran2024procapnet}, on their published many-genome workloads, or
on a comparable public cohort where the study's data are controlled.
DanQ is not run: its weights are unreleased. AlphaGenome
\cite{avsec2026alphagenome} is run through a community PyTorch port with
converted weights.
All runs use the final engine: the generic planner of \cref{sec:design},
fused kernels for ChromBPNet-form residual layers, and the factorization
rule of \cref{eq:rule} for every other convolution. The gain follows how
much work sits in wide layers near the input. BPNet-family and early-pooling
CNNs gain 4.5--25$\times$ against tuned baselines. Deeper pooled CNNs (DeepCRE, Drosophila Basenji)
gain 2.8--3.0$\times$: their receptive fields
widen quickly, so deep contexts are rarely shared.

In the hybrids (Enformer, Borzoi, AlphaGenome) only the convolutional stem is shared;
the transformer, U-Net and heads run densely and are timed. Two things set
the gain: attention caps it, and the scope of the stem plan decides how
close a run gets to that cap. With plans of 16 distinct windows, Enformer's stem runs
5.5$\times$ faster than under dedup (140 against 765\,s), but its transformer
and heads take the same time either way (164 against 170\,s), so the whole
model gains 3.1$\times$ in eager mode. Each small plan recomputes the
content that all of a gene's windows have in common. Planning the stem once
per gene, over all its 852--898 distinct windows, raises the convolutional
row reduction from 6.9$\times$ to 150$\times$ and cuts the stem from 138
to 15\,s, with unchanged planning time (6\,s) and outputs that agree within
$3.6\times10^{-5}$. Peak memory rises from 8.5 to 20.7\,GB. The transformer
and heads, still fed 16 windows at a time, are then 92\% of the run, and
the whole model gains 5.2$\times$ in eager mode. Borzoi behaves the same way: with plans of 4 windows its
stem gains 1.55$\times$ and the whole model 1.17$\times$ (14.1\,GB);
with gene-wide plans the stem falls from 118 to 9\,s and the model gains
1.77$\times$ (48.7\,GB), the dense half being 96\% of the run. Narrow 32-channel
splicing models and small models gain 1.2--2.2$\times$, because a gather
costs a noticeable fraction of a cheap row, and Xpresso gains nothing.

AlphaGenome puts more of its work in convolutions: an encoder pools from
1\,bp to 128\,bp, nine transformer layers follow, and a decoder returns
to 1\,bp through skip connections. We run it on 131\,kb windows of two
Enformer genes (1{,}713 distinct windows), with one encoder plan per gene
and no change to the planner; convolutional rows fall 118$\times$. With
128-bp outputs the decoder is skipped and the encoder is 87\% of the stock
forward. The model then gains 7.9$\times$ compiled (6.7$\times$ eager),
with outputs within $6\times10^{-6}$, at 31.5\,GB against 12.6\,GB. With
all outputs, the decoder and 1-bp heads read transformer activations,
which differ in every window, and are 98\% of \sys{}'s run: the gain is
1.7$\times$ (track outputs within $6\times10^{-6}$, splice-junction counts
within $7\times10^{-3}$). At 524\,kb a gene-wide plan exceeds the 95\,GB
GPU. Plans of 256 windows gain 4.5$\times$ in eager mode at 66\,GB and
plans of 16 windows 3.0$\times$ at 32\,GB; attention caps the gain there
at 5.2$\times$.

The two CLIPNET rows are different published models run on the same TSSs
and individuals. The PyTorch port is a BPNet-form tower (2{,}114\,bp, 512
channels, eight dilated layers, 179{,}378 distinct windows). The TensorFlow
original reads 1\,kb through 64-channel layers with pooling (74{,}090
distinct windows), so its baseline is 147$\times$ cheaper and a gather
costs more of each row. Every baseline is tuned as in \cref{sec:setup}: \texttt{torch.compile}
makes the stock forwards 1.0--1.4$\times$ faster, so gains are 3--30\%
lower than against eager forwards. Pangolin's forward does not compile
fully and gains nothing. Xpresso drops from 1.21$\times$ to parity: 15\,s
of either arm is window dedup, and its two-convolution model takes 5.0\,s
compiled against 5.5\,s for \sys{}'s planning and execution. For the
hybrids we compile both sides, the stock forward and \sys{}'s dense part:
with small plans Enformer gains 2.8$\times$ (the stem is still 80\% of
the compiled forward) and Borzoi 1.09$\times$; with gene-wide plans they
gain 5.1$\times$ and 1.7$\times$. Both
stay in fp32, because the
generic planner's kernels have no mixed-precision path yet.

Tap factorization speeds up the residual dilated towers 1.64--1.69$\times$
(ChromBPNet, the CLIPNET port), as the per-layer ratio predicts, and wide-kernel
32-channel layers 1.08--1.14$\times$ (SpliceAI, Pangolin), where it saves
traffic rather than FLOPs. The CLIPNET original gains 1.13$\times$; the other models
range from 0.99 to 1.07$\times$, because in pooled towers contexts barely outnumber inputs. Our first rule, which
factored every layer with $n_{\text{in}}<n$, made Xpresso 6$\times$ and
DeepCRE 2.7$\times$ slower. Their one-hot first convolutions
($4\to128$ and $4\to64$ channels) then read 32$\times$ and 16$\times$ more
data per row. \Cref{eq:rule} keeps those layers unfactored
and no model loses more than 1\% on this GPU.

\begin{table}[t]
\centering\small
\caption{Published models by family (\cref{sec:bg}), sorted by gain; fp32,
seconds. Dedup: each model's batched stock forward over distinct windows,
eager and tuned with \texttt{torch.compile} (compile time excluded). Gain:
tuned dedup over \sys{}. Factor.: \sys{} with tap factorization
over without. Repeat runs agree within 4\% (Xpresso 15\%).
$^\dagger$random weights (none released); $^\S$5-fold ensemble;
$^\P$\sys{}'s dense part also compiled (303.6 and 317.8\,s eager), stem
planned 16 and 4 windows at a time; $^\ddagger$stem planned once per gene,
baselines rerun with it (180.0 and 210.0\,s eager); $^\ast$PyTorch
port, 131\,kb windows, encoder planned once per gene, dense part compiled
(32.7 and 586.5\,s eager), one run.}
\label{tab:models}
\setlength{\tabcolsep}{2.5pt}
\resizebox{\columnwidth}{!}{%
\begin{tabular}{@{}l l r r r r r@{}}
\toprule
 & & \multicolumn{2}{c}{dedup (s)} & & & \\
\cmidrule(lr){3-4}
model & workload & eager & tuned & \sys{} (s) & gain & factor.\\
\midrule
\multicolumn{7}{@{}l}{\emph{Base-resolution dilated CNNs}}\\
ChromBPNet$^\S$ & 100 SNVs in 6{,}404 haps & 95.3 & 81.7 & 3.2 & 25.5$\times$ & 1.64$\times$\\
CLIPNET (PyTorch port) & 1{,}022 TSS $\times$ 3{,}202 & 1{,}656.9 & 1{,}439.3 & 63.4 & 22.7$\times$ & 1.69$\times$\\
ProCapNet & 1{,}178 TSS $\times$ 898 haps & 314.4 & 290.1 & 64.0 & 4.5$\times$ & 1.07$\times$\\
SpliceAI$^\S$ & 100 SNVs in 6{,}404 haps & 694.0 & 671.7 & 304.7 & 2.2$\times$ & 1.08$\times$\\
Pangolin & 100 loci $\times$ 6{,}404 & 175.6 & 176.1 & 145.3 & 1.21$\times$ & 1.14$\times$\\
\addlinespace
\multicolumn{7}{@{}l}{\emph{Pooled CNNs}}\\
p-SAGE-net$^\dagger$ & 103 genes $\times$ 449 & 222.6 & 201.2 & 12.5 & 16.1$\times$ & 1.00\\
Beluga/ExPecto & 40 genes $\times$ 898 haps & 503.0 & 484.8 & 45.3 & 10.7$\times$ & 1.01\\
Basenji2 & 20 genes $\times$ 898 haps & 255.1 & 246.0 & 43.6 & 5.6$\times$ & 1.00\\
Drosophila Basenji & chr2L $\times$ 18 haps & 58.0 & 55.4 & 18.5 & 3.0$\times$ & 0.99\\
DeepCRE & 1{,}000 genes $\times$ 1{,}135 & 22.7 & 18.4 & 6.5 & 2.8$\times$ & 1.02\\
CLIPNET (TF original) & 1{,}022 TSS $\times$ 3{,}202 & 11.3 & 7.9 & 5.2 & 1.5$\times$ & 1.13$\times$\\
Xpresso & 1{,}178 genes $\times$ 898 & 25.7 & 20.9 & 21.2 & 0.99$\times$ & 1.00\\
\addlinespace
\multicolumn{7}{@{}l}{\emph{Hybrids (convolutional stem shared)}}\\
AlphaGenome$^\ast$, 128-bp outputs & 2 genes $\times$ 898 haps & 217.8 & 186.9 & 23.8 & 7.9$\times$ & --\\
\quad all outputs & & 907.1 & 706.8 & 418.3 & 1.7$\times$ & --\\
Enformer$^\P$ & 6 genes $\times$ 898 haps & 938.0 & 749.8 & 271.4 & 2.8$\times$ & 0.99\\
\quad gene-wide plan$^\ddagger$ & & 941.6 & 729.9 & 143.4 & 5.1$\times$ & --\\
Borzoi$^\P$ & 2 genes $\times$ 898 haps & 370.6 & 332.5 & 306.4 & 1.09$\times$ & 1.00\\
\quad gene-wide plan$^\ddagger$ & & 371.7 & 326.8 & 193.9 & 1.7$\times$ & --\\
\bottomrule
\end{tabular}}
\end{table}

\subsection{Workloads without cross-input gain}
\para{Dense variant scoring.} Scoring each of 2.15M peak SNVs with
centred reference and alternative windows (five folds, \texttt{variant-scorer}
rules) takes 1{,}964\,$\mu$s per variant with the unfused \sys{} engine. That is
8.1$\times$ faster than dense (15{,}954) and 4.7$\times$ faster than per-variant
cones (9{,}312). A hand-written ChromBPNet sliding-window method (reference
tower once over the union of windows, alternatives by cone, cuDNN) takes
2{,}687\,$\mu$s. It computes only 1.04$\times$ \sys{}'s rows (1.12$\times$ with its
length padding), so the 1.37$\times$ gap is kernel efficiency. With the fused
kernel the gap widens to 1.77$\times$: 1{,}460 against 2{,}581\,$\mu$s on the first
20{,}480 chr6 SNVs, two interleaved runs, with identical scores. Each alternative cone here
is unique, so there is little cross-input redundancy to find. The practical
benefit is that the generic engine matches specialised code automatically.
\para{Saturation mutagenesis.} Single-window ISM has only
reference-to-mutant sharing. A reference cone captures all of it, and
\sys{} is 18\% slower (Beluga: 0.133\,s against 0.113\,s per window), and
Yuzu \cite{schreiber2022yuzu} is faster still.
\para{Small, narrow and hybrid models.} See \cref{tab:models}.

%=====================================================================
\section{Limitations and Conclusion}
%=====================================================================
Exact sharing requires local operators: in hybrids, only the
convolutional stem is shared, and attention bounds the gain (Borzoi:
1.7$\times$). The largest published cohorts run hybrids
(\cref{tab:survey}), so the gain there is 1.7--7.9$\times$ with gene-wide
plans and 21--49\,GB of GPU memory (1.1--2.8$\times$ at 9--14\,GB); the 5--25$\times$
gains are on base-resolution and early-pooling CNNs, whose published
cohorts are still small. The gain belongs to the workload: reference-only
uses with random batches and a few distant variants gain nothing. Our cost
model is exact for SNVs; indels need alignment-aware counting. On aligned
VCF data, a well-built allele-keyed cache would match \sys{}'s work; our
advantage there is generality and simplicity, not rows. Whole-chromosome
dense and dedup times are extrapolated from their rates measured on the
s50 sample. Cohorts
beyond 6{,}404 haplotypes are simulated (one demographic model, SNVs only,
calibrated to 1000 Genomes' variant density). Results use one GPU type; the
factorization rule's constants are measured per GPU.

\sys{} turns the redundancy of a population of genomes into fewer GEMM rows:
one per distinct receptive-field substring. This quantity can be predicted
from genotypes. Because content IDs keep each layer's distinct inputs far
fewer than its distinct contexts, tap factorization then computes the GEMMs
over inputs only. Together they give 2.5--3.4$\times$ beyond the best
per-window reference reuse and 15.6$\times$ beyond tuned deduplication on 1000
Genomes with outputs exact to fp32 rounding, and 2.65--2.87$\times$ in TF32 and
bf16, where \sys{} is as accurate as the stock model or more. An ideal
allele-keyed cache comes within 7\% of it, but only given exact variant
coordinates; content IDs need only the sequences. The advantage grows
with the cohort, as the cost model predicts.

\bibliographystyle{ACM-Reference-Format}
\bibliography{ml1}
\end{document}